\documentclass[twocolumn, times]{aastex631}
\usepackage{longtable}

\newcommand{\be}{\begin{displaymath}}
\newcommand{\ee}{\end{displaymath}}
\newcommand{\bea}{\begin{eqnarray*}}
\newcommand{\eea}{\end{eqnarray*}}

\shorttitle{TESS Mission Science}
\shortauthors{Ricker et al.}

\graphicspath{{./}{}}
\usepackage{amsmath}
\usepackage{comment}

\usepackage{hyperref}
\hypersetup{
    colorlinks=true,
    linkcolor=blue,
    filecolor=magenta,      
    urlcolor=cyan,
    pdftitle={Overleaf Example},
    pdfpagemode=FullScreen,
    }

\begin{document}

\def\ltsima{$\; \buildrel < \over \sim \;$}
\def\lsim{\lower.5ex\hbox{\ltsima}}
\def\gtsima{$\; \buildrel > \over \sim \;$}
\def\gsim{\lower.5ex\hbox{\gtsima}}

\title{TESS Mission Update. I. Science Overview}

\correspondingauthor{Joshua N.\ Winn}
\email{jnwinn@princeton.edu}

\author[0000-0003-2058-6662]{George R.\ Ricker}
\affiliation{Department of Physics and Kavli Institute for Astrophysics and
Space Research, Massachusetts Institute of Technology, Cambridge,
MA 02139, USA}

\author[0000-0002-4265-047X]{Joshua N.\ Winn}
\affiliation{Department of Astrophysical Sciences, Princeton University, 4 Ivy Lane, Princeton, NJ 08544, USA}
%\email{jnwinn@princeton.edu}

\author[0000-0001-6763-6562]{Roland Vanderspek}
\affiliation{Department of Physics and Kavli Institute for Astrophysics and
Space Research, Massachusetts Institute of Technology, Cambridge,
MA 02139, USA}
%\email[show]{roland@mit.edu}

\author[0000-0002-1176-3391]{Allison Youngblood}
\affiliation{NASA Goddard Space Flight Center, 8800 Greenbelt Road, Greenbelt, MD 20771, USA}

\author[0000-0002-4715-9460]{Jon M.\ Jenkins}
\affiliation{NASA Ames Research Center, PO Box 1, Moffett Field, CA 94035, USA}
%\email{jon.jenkins@nasa.gov}

\author[0000-0001-9911-7388]{David W.\ Latham}
\affiliation{Center for Astrophysics \textbar\ Harvard \& Smithsonian, 60 Garden St, Cambridge, MA 02138, USA}

\author[0000-0002-6892-6948]{Sara Seager}
\affiliation{Canadian Institute for Theoretical Astrophysics, 60 St.\ George Street, Toronto, ON M5S 3H8, Canada}

\author[0000-0001-8832-4488]{Daniel Huber}
\affiliation{Institute for Astronomy, University of Hawai`i, 2680 Woodlawn Drive, Honolulu, HI 96822, USA}

% Bill Chaplin
\author[0000-0002-5714-8618]{William J.\ Chaplin}
\affiliation{School of Physics \& Astronomy, University of Birmingham, Edgbaston, Birmingham, B15 2TT, UK}
%\email{W.J.Chaplin@bham.ac.uk}

\author[0000-0002-9113-7162]{Michael~M.~Fausnaugh}
\affil{Department of Physics \& Astronomy, Texas Tech University, Lubbock TX, 79409-1051, USA}
% Michael.Fausnaugh@ttu.edu

\author[0000-0001-9269-8060]{Michelle Kunimoto}
\affiliation{Department of Physics and Astronomy, University of British Columbia, 6224 Agricultural Road, Vancouver, BC V6T 1Z1, Canada}
%\email{mkuni@phas.ubc.ca}

\author[0000-0002-0514-5538]{Luke~G.~Bouma}
\affiliation{Caltech/IPAC, Pasadena, CA 91125, USA}
%\email{lbouma@ipac.caltech.edu}

\author[0000-0000-0000-0000]{Matthew J.\ Payne}
\affiliation{Minor Planet Center, Center for Astrophysics \textbar\ Harvard \& Smithsonian, 60 Garden St, Cambridge, MA 02138, USA}

\author[0000-0002-5873-1864]{Deborah~F.~Woods}
\affiliation{MIT Lincoln Laboratory, Lexington, MA 02421, USA}

\author[0000-0001-5449-2467]{Andr\'as P\'al}
\affil{Konkoly Observatory, HUN-REN Research Centre for Astronomy and
Earth Sciences, Konkoly-Thege Mikl\'os \'ut 15-17., H-1121 Budapest, Hungary}
%\email{apal@szofi.net}

% Tom Barclay
\author[0000-0001-7139-2724]{Thomas Barclay}
\affiliation{NASA Goddard Space Flight Center, 8800 Greenbelt Road, Greenbelt, MD 20771, USA}
%\email{thomas.barclay@nasa.gov}

\author[0000-0003-0442-4284]{Patricia T.\ Boyd}
\affiliation{NASA Goddard Space Flight Center, 8800 Greenbelt Road, Greenbelt, MD 20771, USA}

\author[0000-0001-8020-7121]{Knicole D.\ Col\'{o}n}
\affiliation{NASA Goddard Space Flight Center, 8800 Greenbelt Road, Greenbelt, MD 20771, USA}

\author[0000-0003-2313-467X]{Diana Dragomir}
\affiliation{Department of Physics and Astronomy, The University of New Mexico, 210 Yale Blvd NE, Albuquerque, NM 87106, USA}

\author{the TESS mission}
\affiliation{}

\begin{abstract}

Since its launch in 2018, NASA’s Transiting Exoplanet Survey Satellite (TESS) has been conducting an all-sky survey for transiting planets orbiting bright, nearby stars. By design, TESS targets stars that are amenable to detailed follow-up observations to determine planetary masses, orbital parameters, and atmospheric properties. In parallel, TESS provides high-cadence optical photometry for a broad range of astrophysical applications. 
This article reviews the scientific goals and principal results of the TESS mission. 
To date, TESS has identified $\approx$8{,}000 planet candidates, including $\approx$1{,}000 confirmed planets with a broad range of sizes, orbital periods, host star
characteristics, and system architectures. These discoveries have made possible detailed studies of small planets and their atmospheres, young planetary systems, and rare objects that probe extreme stages of planetary and stellar evolution. 
Beyond its original exoplanet objectives, the combination of all-sky coverage, weeks-long observing intervals, and publicly available full-frame images has made TESS a community resource for investigating stellar variability, optical transients, and moving objects throughout the Solar System.

\end{abstract}

\keywords{Space telescopes (1547), Sky surveys (1464), Time domain astronomy (2109), Exoplanet astronomy (486), Transits (1711), Stellar astronomy (1583), Asteroseismology (73), Stellar oscillations (1617), Transient sources (1851), Asteroids (72),  Small Solar System bodies (1469)}

\section{Introduction}

Surveys for transiting planets have two complementary scientific roles: measuring the demographics of
planetary systems and identifying individual planets
for closer study. NASA's Kepler mission
demonstrated the extraordinary value of the
first role, establishing that Sun-like
stars often have compact systems of small planets
\citep{Borucki+2010, Fabrycky+2014}.
NASA's Transiting Exoplanet Survey Satellite (TESS)
was designed with greater emphasis on the second
role, with the main objective of surveying
nearly the entire sky for planets transiting
nearby, bright stars \citep{Ricker2015}.
The shift in emphasis has allowed TESS to
deliver planets whose masses, atmospheres, and orbital
properties can be more readily investigated through
follow-up observations.

The resulting survey data have also proven useful
well beyond the original exoplanet objectives.
By routinely recording full-frame
images, TESS provides nearly continuous photometry
of sources throughout its wide fields of view during each
observing campaign,
enabling
studies of stellar oscillations, rotation, and magnetic activity; optical transients such as supernovae and the counterparts of
gamma-ray bursts; and Solar System objects including asteroids and comets. As the mission has progressed through successive
extensions, its scientific program has evolved
in response to new discoveries, advances in data processing,
and the interests of an increasingly broad community
of investigators. Repeated observations of previously surveyed
fields have also extended
the range of accessible timescales, opening up new
scientific opportunities.

This article reviews the scientific objectives
and principal results of the TESS mission to date.\footnote{For pre-launch descriptions of the mission, see \cite{Ricker2015} and \cite{Sullivan2015};
for a more pedagogical overview, see \cite{Winn2024}.
For a review of space-based time-domain astrophysics
that includes TESS and other missions, see \cite{Huber2026}.} We begin with the mission's initial motivation and historical development (Section~\ref{sec:History and Motivation}),
followed by a brief overview of spacecraft, its orbit, and the data processing framework (Section~\ref{sec:Overview of Mission Elements}) --- topics that are treated in greater detail in companion articles within this volume. 
The remaining sections survey the mission's scientific contributions
in exoplanet science
(Section~\ref{sec:Exoplanet Science}),
stellar astrophysics
(Section~\ref{sec:Stellar Astrophysics}),
optical transients
(Section~\ref{sec:Optical Transients}), and
Solar System studies (Section~\ref{sec:Solar System Science}).

\section{History and Motivation}
\label{sec:History and Motivation}

\begin{figure*}% [H!]
\centerline{\includegraphics[width=0.8\textwidth]{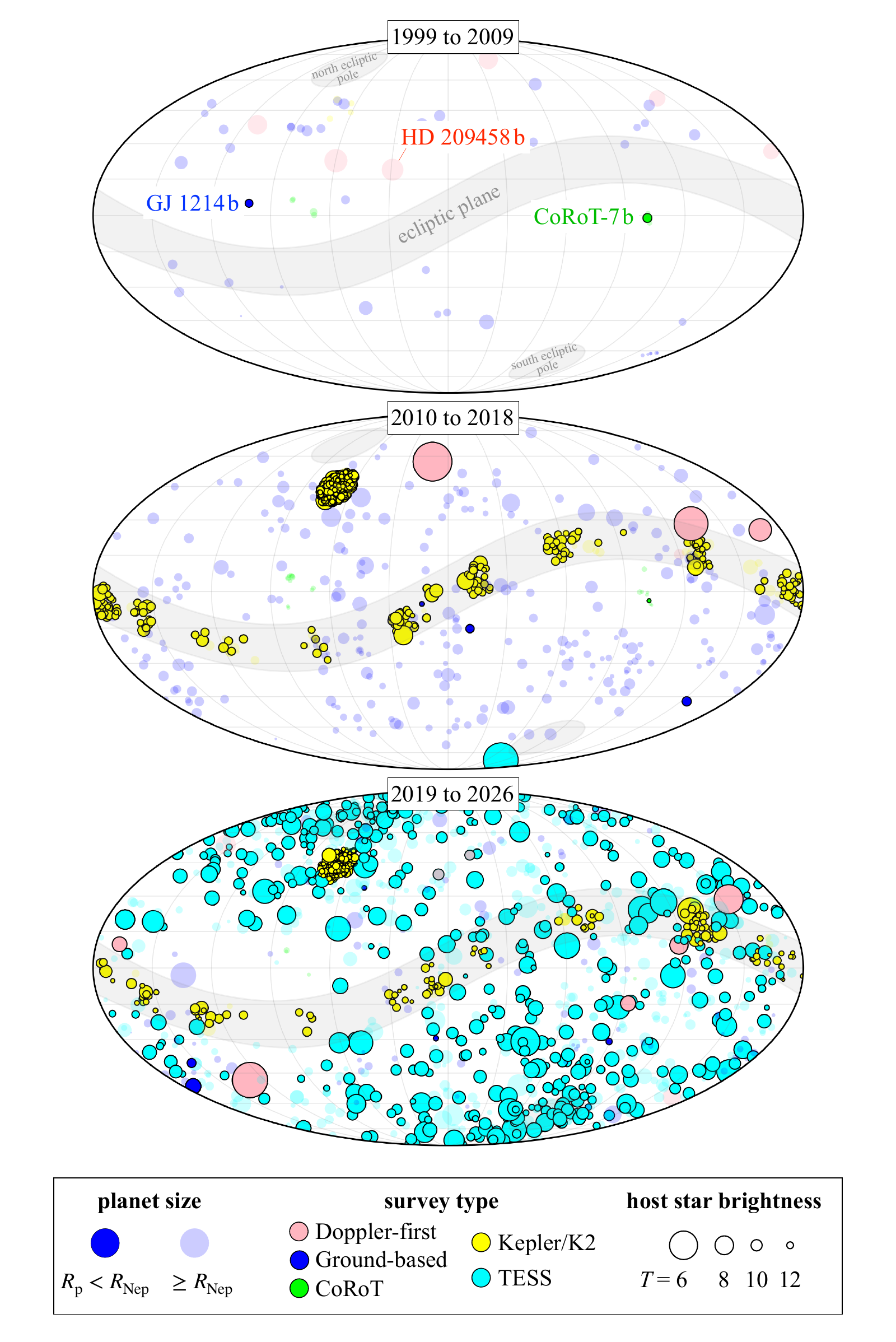}}
\caption{Three eras of transiting planets.
Each all-sky equatorial projection shows the locations of transiting planets
confirmed during a particular time interval. Point color indicates
the type of survey.
Semitransparent symbols represent planets
larger than Neptune. Symbol size conveys the TESS apparent
magnitude of the host star.
{\bf (Top)} Early ground-based discoveries were dominated by
large planets orbiting bright stars and were distributed across
the sky.
{\bf (Middle)} The Kepler/K2 era provided an abundance of small
planets within Kepler's original field and a series of smaller
concentrations within the ecliptic fields observed by K2,
reflecting deep observations of limited sky areas around
relatively faint stars.
{\bf (Bottom)} TESS planets are distributed across nearly the
entire sky and include numerous small planets orbiting relatively
bright stars, providing favorable targets for follow-up
observations.
The total numbers of planets in the three panels are
61, 2964, and 1776, respectively,
of which 0, 43, and 283 are smaller than Neptune and orbit stars with $T<10$.
Of the 326 small planets orbiting bright stars,
259 (79\%) were discovered by TESS and 51 (16\%)
by Kepler/K2.
Figure adapted from \cite{Winn2024}.
\label{fig:History}}
\end{figure*}

Figure~\ref{fig:History} illustrates the evolution of transit surveys
over the past few decades, and the differing selection
effects of ground-based surveys, Kepler/K2, and TESS.
The first known transiting exoplanet,
HD\,209458\,b, was discovered
in a Doppler survey and was later found to transit its
host star \citep{Charbonneau2000,Henry2000}.
The first planet discovered in a photometric transit survey
was OGLE-TR-56\,b, which was identified as a candidate by the Optical
Gravitational Lensing Experiment (OGLE) and confirmed
through Doppler spectroscopy
\citep{Udalski+2002,Konacki+2003}.
Over the following decade,
dozens more transiting planets were discovered using
ground-based optical surveys.
These efforts were strongly biased toward detecting hot Jupiters, owing to the higher
geometric transit probabilities of close-in planets and the larger photometric signals produced by gas giants. 

Early transit surveys also showed that periodic dimming events are frequently caused by astrophysical false positives, such as unresolved blends of eclipsing binary systems with brighter stars \citep{Brown2003,Pont+2005,Torres2011}. Distinguishing these cases from genuine planetary transits proved challenging.
Robust confirmation of transiting planets generally required spectroscopic observations to rule out stellar companions and measure planetary masses through the Doppler method. Because precise Doppler measurements are increasingly demanding for fainter stars, the surveys that had monitored
bright stars with small-aperture, wide-field telescopes
were often better positioned to confirm planets than deeper surveys
of narrower fields. Bright host stars also facilitated follow-up
photometry and spectroscopy with a wider range of observing facilities,
including telescopes with modest apertures.

These considerations informed the motivation and design of TESS, which can be viewed as a space-based extension of the early wide-field, small-aperture, ground-based transit surveys \citep[e.g.,][]{Bakos+2004,Pollacco+2006,Pepper+2007}. The mission was initially conceived in 2006 as a collaboration between the Massachusetts Institute of Technology and the Harvard–Smithsonian Center for Astrophysics,
with the goal of greatly expanding the known
sample of transiting hot Jupiters. Smaller transiting planets were also envisioned, but at that time, the occurrence rate of close-orbiting planets smaller than Neptune was largely unconstrained.

Following initial attempts to secure private funding, the TESS team expanded to include collaborators at NASA Ames Research Center and
submitted a proposal in 2008 to NASA's Small Explorer (SMEX) program. The proposed design featured six wide-field cameras in a low-Earth, equatorial orbit, motivated in part by the availability of existing ground station infrastructure from the earlier HETE-2 mission \citep{Ricker2003}. 
Although the proposal was selected for a preliminary mission concept study, it was not selected for flight development. In retrospect, the proposed spacecraft orbit would have presented challenges for high-precision photometry, including Earth occultations, scattered light, and pointing disturbances associated with interactions with Earth's magnetic field.

A revised concept was submitted in 2011 to NASA's Explorer Program, which allowed for a higher cost cap. This redesign introduced a high-Earth, highly elliptical orbit optimized for long, continuous observing intervals and improved photometric stability. The new design required an onboard propulsion system, increasing mission complexity, and the number of cameras was reduced from six to four to remain within budget. Additional institutional partners included NASA Goddard Space Flight Center, Orbital Sciences Corporation, and the Space Telescope Science Institute.

The interval between proposal cycles allowed the mission concept to benefit from the early results of the CoRoT mission \citep{Baglin2006} and the Kepler mission \citep{Borucki+2010}. These missions, which monitored relatively faint stars over limited sky areas, demonstrated the power of space-based transit photometry. From a low-Earth orbit, CoRoT detected several dozen giant planets as well as CoRoT-7\,b, the first transiting super-Earth orbiting a Sun-like star \citep{Leger2009}. Kepler, operating from 2009 to 2013 in a heliocentric orbit, ultimately discovered thousands of transiting planets and established that planets with sizes between those of Earth and Neptune commonly occur in short-period orbits around Sun-like stars
\citep{Borucki2016}.
The case for TESS became more firmly centered on the study of these relatively small planets.
A central motivation for TESS was to shift the focus of transit surveys from the distant statistical samples revealed by Kepler to the nearest and most observationally favorable systems. 
To this end, TESS was designed to survey nearly the entire sky, monitoring stars that are typically much brighter than those observed by Kepler.
The main trade-off is that TESS typically dwells on a given field
for 27 days, much shorter than Kepler’s nearly continuous four-year observations of a single field.

NASA selected TESS for development in April 2013. Shortly thereafter, the Kepler mission suffered the failure of a second reaction wheel, preventing continued observations of its original field. The spacecraft was subsequently repurposed as the K2 mission, observing a sequence of fields along the ecliptic plane using a modified pointing strategy \citep{Howell+2014}. Together, the Kepler and K2 missions surveyed approximately 6\% of the sky before operations concluded in October 2018. By that point, the TESS survey was already underway.
The TESS spacecraft was launched from Cape Canaveral aboard a SpaceX Falcon 9 rocket on April 18, 2018, and began science operations on July 25, 2018.

\section{Overview of Mission Elements}
\label{sec:Overview of Mission Elements}

\subsection{Spacecraft and Cameras}

\begin{figure}% [H!]
\centerline{\includegraphics[width=0.55 \textwidth]{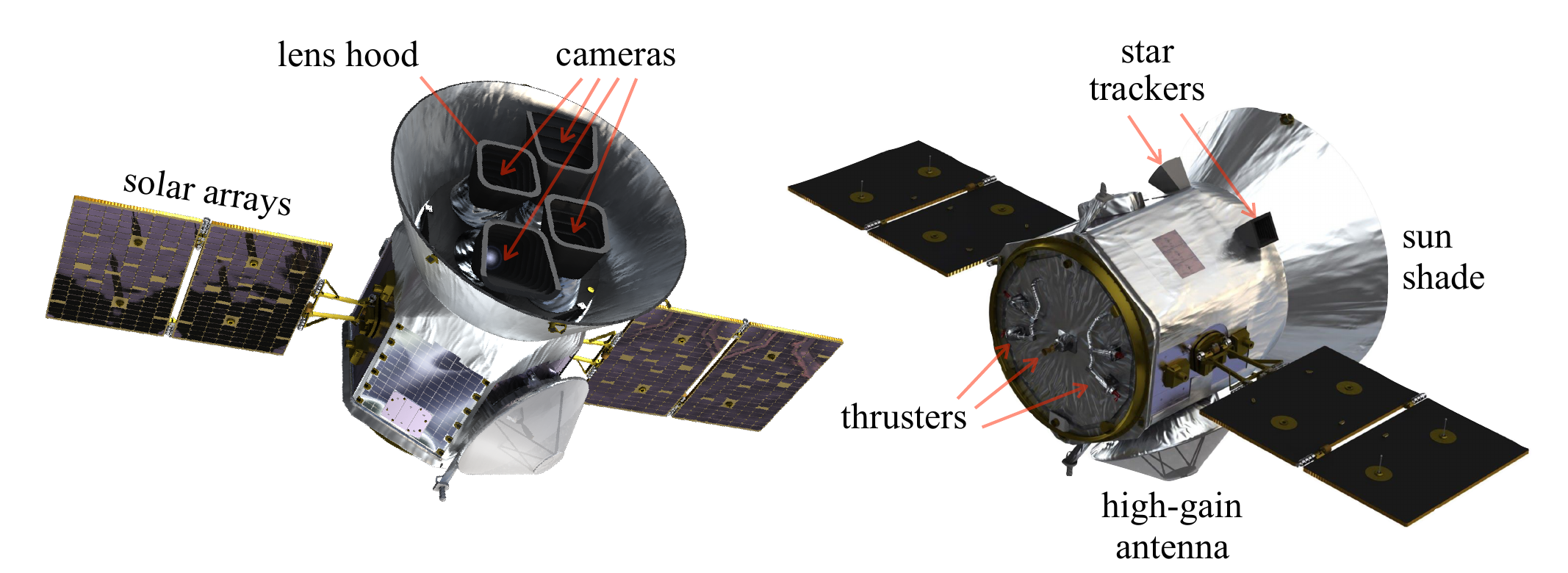}}
\caption{The TESS spacecraft, showing two views of the
four-camera instrument and spacecraft bus.
Labeled components include the wide-field cameras,
lens hoods, sun shade, star trackers, solar arrays,
thrusters, and high-gain antenna.
\label{fig:spacecraft}
}
\end{figure}

The TESS spacecraft, illustrated in Figure~\ref{fig:spacecraft}, was built by Orbital Sciences Corporation (now part of Northrop Grumman) and is based on the LEOStar-2/750 bus. Major subsystems include the four-camera instrument, an onboard Data Handling Unit (DHU), deployable solar arrays, and high- and low-gain antennas for communication.

\begin{figure}% [H!]
\centerline{\includegraphics[width=0.5\textwidth]{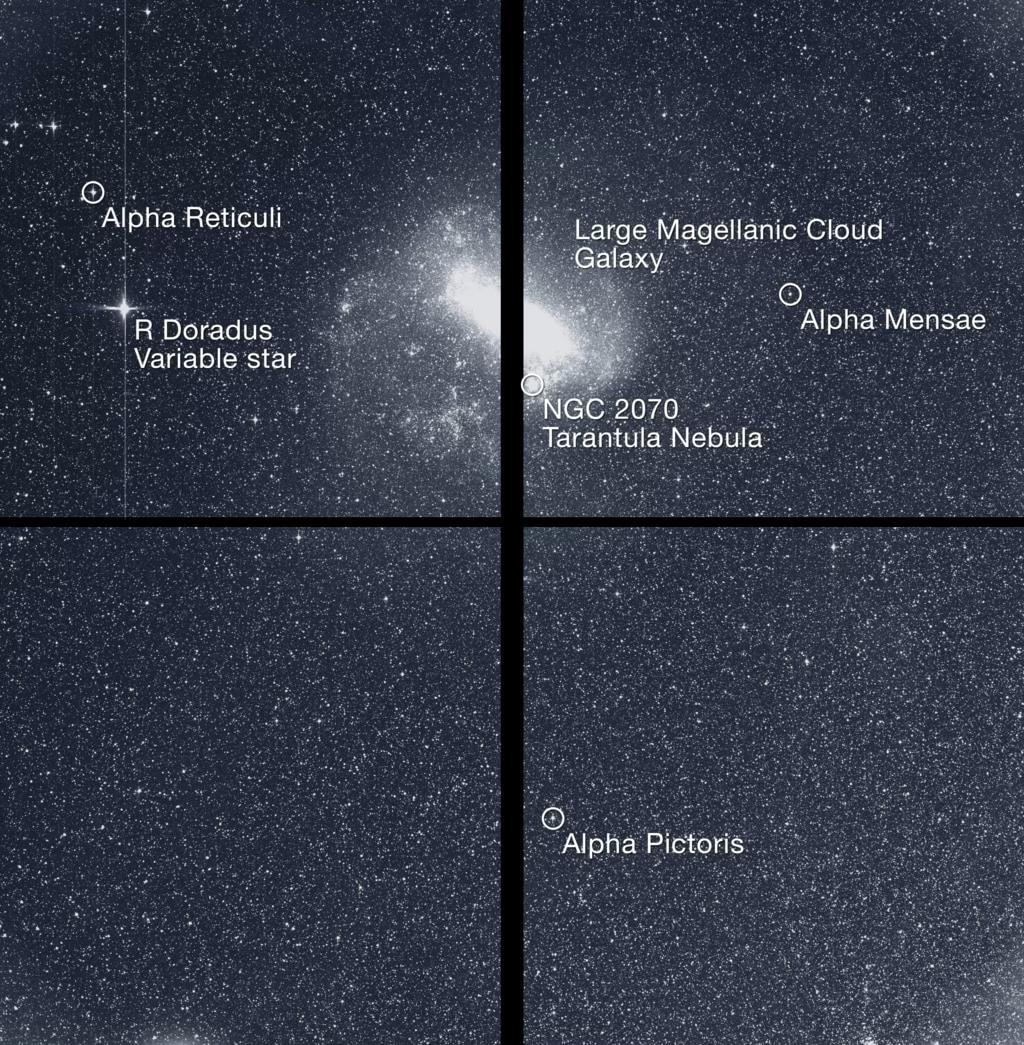}}
\caption{First-light image from TESS (acquired 2018 August 7), showing the $24^\circ \times 24^\circ$ field of view of a single camera. The quadrant structure is due to the four separate CCDs. Some prominent astronomical objects are labeled.
\label{fig:first_light_image}
}
\end{figure}

The optics and sensors of the four identical wide-field cameras were jointly developed by MIT’s Kavli Institute for Astrophysics \& Space Research and MIT Lincoln Laboratory.
A single camera has a 10.5\,cm entrance pupil diameter
and an $f$/1.4 optical system that forms
an image on an array of four charge-coupled
devices (CCDs). Each device has an active imaging region
of $2048\times 2048$ pixels. They are arranged
into a $2\times 2$ mosaic, giving each camera
a total of $4096\times 4096$ imaging pixels,
with narrow gaps between the CCDs (see Figure~\ref{fig:first_light_image}).
The effective collecting area is 63\,cm$^2$
over a bandpass spanning approximately 600--1000\,nm. This red-optical response enhances sensitivity to cool, low-mass stars while maintaining broad applicability for time-domain astrophysics. 

The four cameras are arranged to produce a combined field of view of $24^\circ \times 96^\circ$, covering approximately 5.5\% of the sky at any given time (see Figure~\ref{fig:sectors}).
Because of the relatively
large pixel scale (21~arcsec~pixel$^{-1}$)
and undersampled stellar images,
blending of light from nearby sources
is often a significant consideration in analyzing TESS photometry.
Such blending can reduce the amplitude of fractional photometric
variations and, in the case of transit-like signals,
introduce ambiguity about which star is being eclipsed
\citep{Sullivan2015, Guerrero+2021}.

\subsection{Spacecraft orbit}

The TESS orbit was designed to mitigate the problems of a
low-Earth orbit while also avoiding the cost and communication constraints associated with a Sun–Earth L2 orbit \citep{Gangestad2013}.
TESS operates in a highly elliptical orbit with an average period of
about 13.7~days and typical perigee and apogee distances of 17 and 59 Earth radii. 
This configuration allows for long, uninterrupted observing intervals of nearly two weeks, provides a stable thermal environment,
avoids the Earth's radiation belts,
and allows for regular opportunities for high-rate data downlink. 
The reduction in thermal variations and Earth occultations,
in particular, is important for achieving the high photometric precision required for transit detection.

The orbit was designed to be in a 2:1 resonance with the Moon,
with the spacecraft completing two Earth orbits
during one lunar sidereal period.
At successive apogees, the Moon alternately leads and trails
the spacecraft by approximately 90$^\circ$,
causing the accumulated lunar perturbations to largely cancel,
an important factor in maintaining long-term dynamical stability.
The orbit is also inclined by about
40$^\circ$ to the ecliptic, reducing the frequency of eclipses and maintaining favorable illumination of the solar arrays.

Following launch, the spacecraft reached its operational orbit through a sequence of maneuvers that included a lunar flyby. 
Only a small fraction of the available hydrazine propellant was required for orbit insertion, and no routine station-keeping is needed. Propellant is used primarily for reaction-wheel desaturation, and the remaining amount of fuel is not expected to be the limiting factor in the spacecraft's operational lifetime.

\subsection{Operations}

\begin{figure}% [H!]
\centerline{\includegraphics[width=0.4\textwidth]{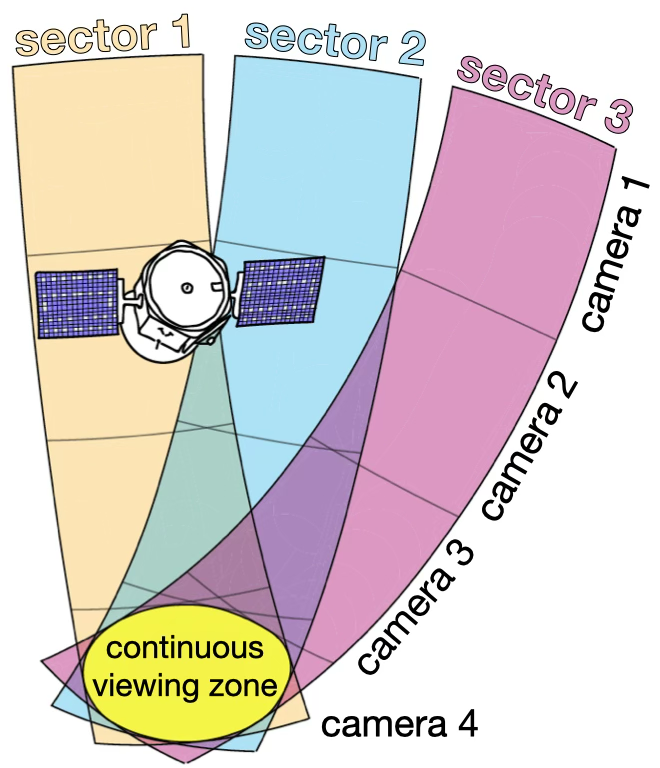}}
\caption{Schematic of the original
TESS observing strategy. Each sector corresponds to the combined $24^\circ \times 96^\circ$ field of view of the four cameras. The spacecraft observed one sector for two orbits before stepping in ecliptic longitude. Overlap between sectors increases toward the ecliptic poles, producing continuous viewing zones with extended time coverage. More recent modifications to the observing strategy are described in Section~\ref{sec:Discussion and Outlook}. Figure adapted from \cite{Barclay2018}.
\label{fig:sectors}}
\end{figure}

TESS surveys the sky in a sequence of overlapping rectangular sectors.
In the initial survey, each ecliptic hemisphere was divided into
13 sectors, and each sector was observed for two orbits
before advancing in ecliptic longitude to keep the field of view
near the anti-solar direction (see Figure~\ref{fig:sectors}).
As a result, most stars were observed for $\approx$27 days at a time,
while those near the ecliptic poles benefited from nearly
continuous coverage for up to a year.
The observing strategy has evolved over time to mitigate scattered light from the Earth and Moon and to improve sky coverage. These changes include
adjustments to sector placement and dedicated observations of low ecliptic latitudes
(see Table~\ref{tab:mission_phases}). By the end of 2026,
TESS will have observed
approximately 98\% of the sky,
including 90\% in two or more sectors
and 77\% in three or more sectors.

\begin{deluxetable*}{lcc ccc}
\tablecaption{Evolution of the TESS observing strategy
\label{tab:mission_phases}}
\tabletypesize{\small}
\tablewidth{0pt}
\tablehead{
\colhead{Mission Phase} &
\colhead{Dates} &
\colhead{Sectors} &
\colhead{FFI (s)} &
\colhead{TPF (s)} &
\colhead{Principal Features and Changes}
}
\startdata
Prime
 & Jul~2018--Jul~2020
 & 1--26
 & 1800
 & 120
 & 13 sectors per hemisphere; 27-day sectors \\
First Extended
 & Jul~2020--Sep~2022
 & 27--55
 & 600
 & 20, 120
 & Introduced ecliptic plane coverage \\
Second Extended
 & Sep~2022--Sep~2025
 & 56--96
 & 200
 & 20, 120
 & Introduced apogee downlinks \\
Third Extended
 & Sep~2025--Sep~2028
 & 97--134
 & 200
 & 20, 120
 & 54-day sector trials; increased sector overlap
\enddata
\tablecomments{FFI = full-frame image; TPF = target pixel file.}
\end{deluxetable*}

Attitude control is provided by reaction wheels,
with occasional momentum dumps using thrusters to
counteract torques from solar radiation pressure.
The cameras continuously acquire 2~s exposures, which are combined onboard to produce two principal data products: full-frame images (FFIs), initially recorded at 1800~s cadence and subsequently at 600~s and 200~s cadences; and target pixel files (TPFs), containing subarrays around preselected stars at 120~s or 20~s cadence.
The shorter cadences were introduced
to improve sensitivity to
rapid variability (see Section~\ref{sec:Discussion and Outlook}).
Routine communication with the spacecraft is conducted through NASA's Deep Space Network. During TESS's Prime Mission, data were downlinked near perigee. Beginning with the Second Extended Mission in September 2022,
downlinks are also performed near apogee to accommodate the larger data volumes associated with shorter FFI cadences.

\subsection{Data Processing and Archiving}

On the ground, TESS data are processed to produce
calibrated images, light curves, and lists of candidate
transiting planets.
The Science Processing Operations Center (SPOC) pipeline, operated at NASA Ames Research Center and derived from the Kepler pipeline, calibrates TESS images, produces light curves, and performs automated searches for periodic transit signals \citep{Jenkins2016}. Originally focused on preselected targets observed at short cadence, SPOC processing has been extended to a broader range of stars
in the FFIs \citep{TESSSPOC2020}.
The Quick Look Pipeline (QLP), operated at MIT, processes FFIs to generate light curves for millions of stars and searches them to identify additional transit candidates \citep{Huang2020,Kunimoto+2022}.
Candidates identified by these pipelines undergo automated
diagnostic tests as well as human review by the TESS Science
Office, leading to the designation of TESS Objects of Interest (TOIs)
for follow-up investigation \citep{Guerrero+2021}.
The calibrated images, light curves, and associated
data products are publicly available through the
Mikulski Archive for Space Telescopes (MAST) at the Space Telescope Science Institute,
without any proprietary period.

In addition to SPOC and QLP, 
a variety of other software tools and services
are available to analyze TESS data.
These include Lightkurve
\citep{Lightkurve2018}
for time-series analysis,
TESScut
\citep{Brasseur2019}
for extracting time series of image cutouts from FFIs,
and the cloud-based Timeseries Integrated Knowledge Engine (TIKE) available through MAST. The TESS user community
has also developed complementary 
photometric pipelines and
light-curve collections, including {\tt eleanor}
\citep{Feinstein2019},
the Cluster Difference Imaging Photometric Survey
(CDIPS; \citealt{Bouma2019}),
and the TESS-Gaia Light Curve project
(TGLC; \citealt{HanBrandt2023}).
These offer alternative approaches to photometric extraction, detrending, and the mitigation of source blending.

Although TESS was optimized for observations of bright stars,
its scientific reach has been extended to fainter sources.
The Faint Star Search project applied additional automated and manual vetting to transit signals identified by QLP, yielding more than 1{,}600 new planet candidates around stars as faint as $T=13.5$ during the Prime Mission \citep{Kunimoto+2022}. 
The T16 project performed a systematic transit search of stars as faint as 
$T=16$, identifying more than 10{,}000 additional candidates \citep{Roth+2026}. For other applications, image subtraction and the combination of multiple exposures have enabled measurements of sources as faint as 20th--21st magnitude, depending on the timescale, background conditions, and amplitude of variability \citep{RiceLaughlin2020, Fausnaugh+2023, Mo+2023}.

\subsection{Follow-up Observations}
\label{subsec:Follow-up Observations}

TESS photometry alone is generally insufficient to establish the planetary nature of a transit signal or determine the planet's mass.
The TESS Follow-up Observing Program (TFOP) coordinates ground- and space-based observations to validate and characterize TESS planet candidates. 
This voluntary program includes hundreds of participants worldwide and is organized into working groups focused on complementary techniques:
deep imaging with higher angular resolution to detect nearby companions,
time-series photometry with higher
angular resolution to identify the source of transit signals, reconnaissance spectroscopy
to screen for false positives and refine stellar parameters,
and precise Doppler monitoring to
determine planetary masses. Coordination is facilitated by the Exoplanet Follow-up Observing Program (ExoFOP), a platform for data sharing and collaborative analysis maintained by the NASA Exoplanet Science Institute.
Funding has also been made available for ground-based
follow-up observations by TESS's General Investigator program.

\section{Exoplanet Science}
\label{sec:Exoplanet Science}

\begin{figure*}% [H!]
\centerline{\includegraphics[width=0.8\textwidth]{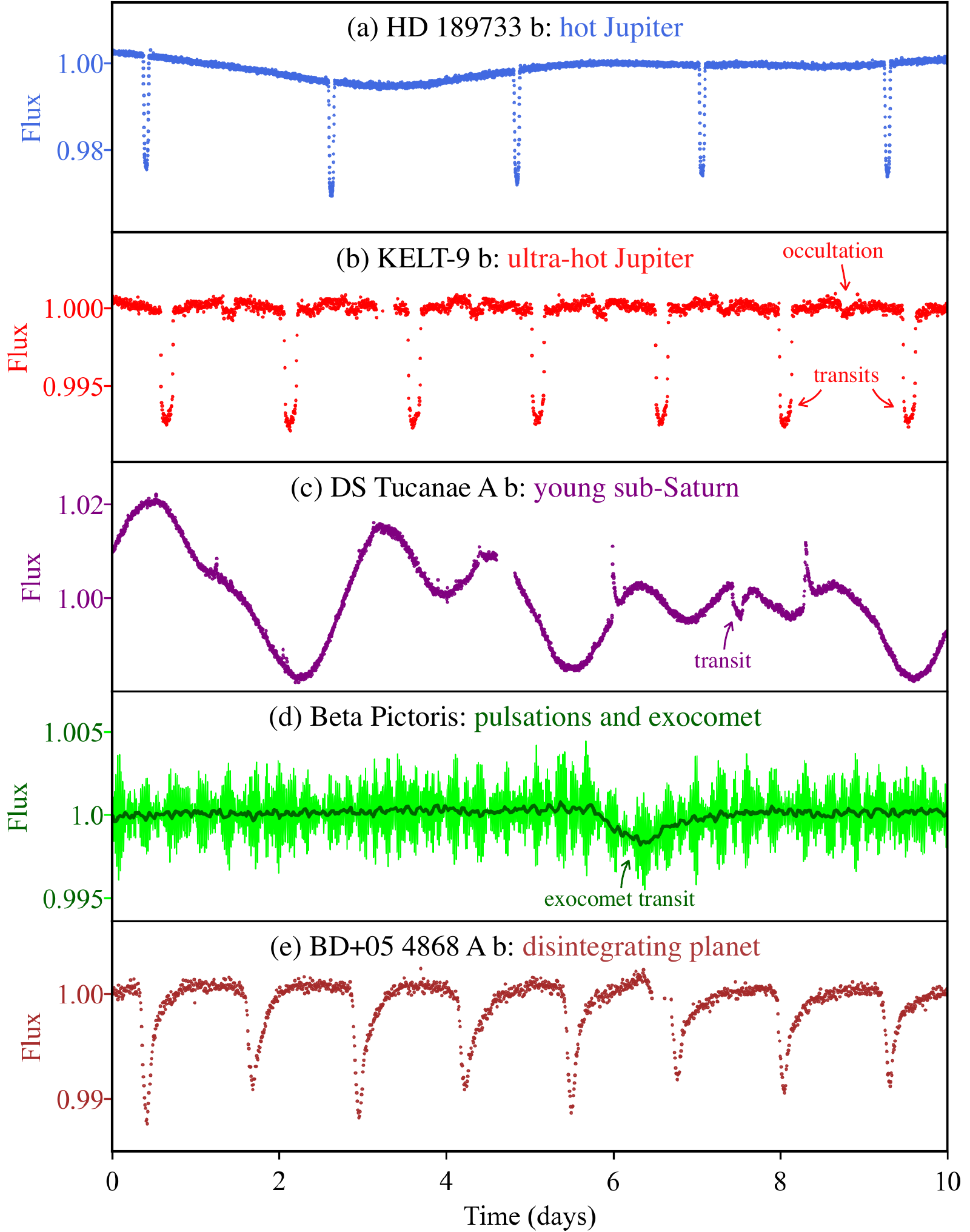}}
\caption{
A gallery of TESS light curves illustrating the diversity
of transiting planets and related phenomena.
Each panel shows ten days of observations, with an
independent time origin and flux normalization.
{\bf (a)} HD~189733\,b, one of the earliest
known hot Jupiters \citep{Bouchy+2005},
exhibiting deep, regularly spaced transits.
{\bf (b)} KELT-9\,b, an ultra-hot Jupiter
orbiting
a rapidly rotating star \citep{Gaudi+2017}.
The light curve
displays the planet's occultations by the star
as well as an asymmetric transit profile,
which has been used
to constrain the stellar obliquity
\citep{Ahlers+2020}.
{\bf (c)} DS~Tuc~A\,b, a young
$5.7\,R_\oplus$ planet orbiting a 45-Myr-old star
\citep{Newton+2019}.
The transit is superimposed on rotational brightness
variations due to starspots, along with occasional
stellar flares.
{\bf (d)} $\beta$~Pictoris, exhibiting rapid
$\delta$~Scuti pulsations. The binned light curve
(darker green) reveals an asymmetric dimming event
attributed to a transiting exocomet \citep{Zieba+2019}.
{\bf (e)} BD+05~4868~Ab, a disintegrating rocky
planet. The transits have
variable depths and asymmetric profiles, interpreted
as extinction by dust escaping from the planet \citep{Hon+2025}.
\label{fig:PlanetGallery}
}
\end{figure*}

As of December 2026, the official TESS Objects of Interest (TOI) catalog contains 8{,}175 entries, of which 1{,}028 have been confirmed through follow-up observations.\footnote{Based on the \href{https://exoplanetarchive.ipac.caltech.edu}{NASA Exoplanet Archive} \citep{Christiansen+2025}, queried on December 6, 2026.}
The main contributions of TESS to exoplanet science
include the characterization of small planets and their
atmospheres, the discovery of planets in extreme environments,
studies of young planetary systems and unusual orbital
architectures, and statistical investigations of planetary populations.
The diversity of transit signals and related photometric
phenomena observed by TESS is illustrated in
Figure~\ref{fig:PlanetGallery}, ranging from the regular
transits of hot Jupiters to the irregular obscurations
produced by disintegrating rocky bodies.

\subsection{Initial Scientific Objectives}
\label{subsec:Initial Scientific Objectives}

\begin{figure*}% [H!]
\centerline{\includegraphics[width=1.0\textwidth]{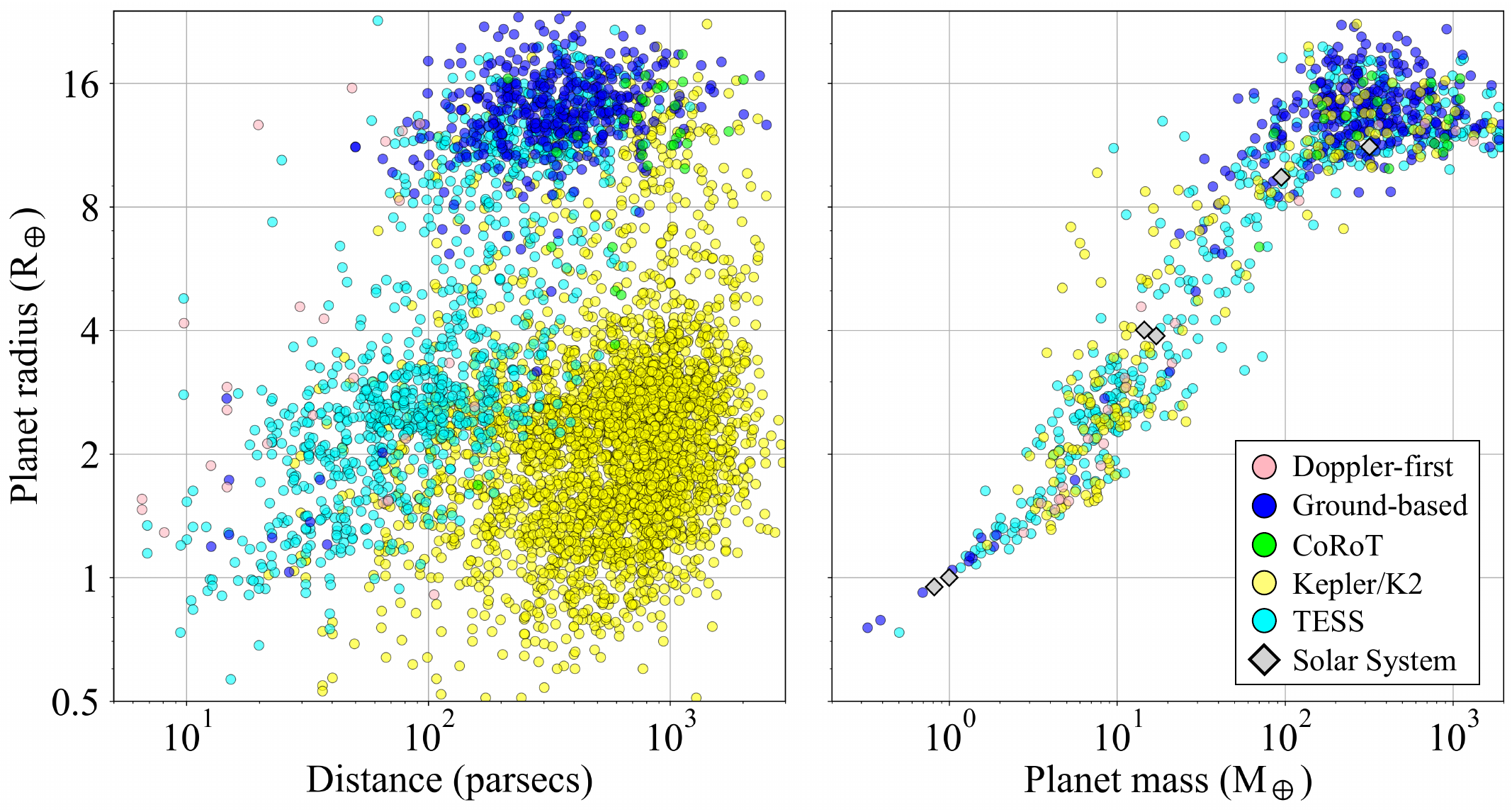}}
\caption{TESS has greatly expanded the sample of nearby,
small transiting planets.
{\bf Left:} Planet radius versus distance from the Solar System.
Ground-based transit surveys (blue) discovered mainly giant
planets. Kepler/K2 (yellow) revealed a large population of
smaller planets, and TESS (cyan) is finding the nearest
examples. TESS was responsible
for discovering the transits of 405 (76\%)
of the 532 known transiting
planets smaller than Neptune
within 100 pc.
{\bf Right:} Planet radius versus mass for planets with
both quantities measured to a precision of 20\% or better.
One of the highest-priority objectives of the original
TESS mission was to measure the masses of at least 50
planets with $R_p<4\,R_\oplus$. As of December 2026,
the TESS sample includes 164 planets meeting these size and
measurement-precision criteria.
\label{fig:RadiusMassDistance}}
\end{figure*}

TESS's initial scientific objectives
were formulated in the context of the major open questions in exoplanet science circa 2011.
The overarching goal was to extend the study of exoplanets beyond gas giants to the regime of planets smaller than Neptune,
whose physical properties were poorly constrained.
In particular, TESS was designed to enable measurements of both radii and masses for a large sample of such planets, thereby elucidating the distinction between predominantly rocky planets (super-Earths) and volatile- or gas-rich small planets (mini-Neptunes). Establishing the mass–radius relation for small planets is essential for constraining their bulk compositions, internal structures, and formation histories, and for interpreting atmospheric measurements.
Accordingly, one of the mission's Level 1 Science Requirements was
discovering and determining
the masses of at least 50 transiting planets smaller than $4\,R_\oplus$. This requirement has been fulfilled (Figure~\ref{fig:RadiusMassDistance}), and the resulting measurements have helped to establish
the diversity of small-planet compositions.

A second Level 1 Science Requirement
was to identify optimal targets for atmospheric characterization with the James Webb Space Telescope (JWST) and other facilities. At the time of mission design, the anticipated launch date and limited lifetime of JWST placed a premium on early identification of favorable targets --- namely, transiting planets orbiting bright stars with large expected atmospheric signals. This objective has also been achieved. TESS was responsible for discovering 76\% of the planets smaller than Neptune
that have been observed or scheduled for observation with
JWST.\footnote{Based on the 
\href{https://www.stsci.edu/~nnikolov/TrExoLiSTS/JWST/trexolists.html}{TrExoLiSTS database} \citep{Nikolov+2022}, queried on November 2, 2026.}
TESS discoveries also form a large proportion of the targets
in major coordinated observing programs with both JWST and the Hubble Space Telescope (HST). These include 
the Rocky Worlds Program, which is using 500 hours with JWST and
250 orbits with HST \citep{Redfield2024}, and
the 625-orbit HST Survey of Transiting Exoplanets in Lyman-alpha \citep{Loyd2024}.
Another beneficiary of TESS discoveries is NASA's Pandora SmallSat mission, which draws approximately half of its 20 primary targets from TESS discoveries and aims to disentangle stellar contamination from planetary atmospheric signals \citep{Barclay+2025, Gilbert+2026}.

The TESS Prime Mission was formally certified by NASA in October 2021 as having met its Level 1 Science Requirements. Since then, the mission has entered a series of extended operations, during which it has continued to discover and characterize transiting planets while broadening its scientific scope. The principal results of the Prime and Extended Missions are summarized in the following sections.

\subsection{Hot Neptunes}

Planets with sizes and masses comparable to Neptune
are conspicuously scarce at orbital periods shorter
than a few days, a feature of the exoplanet population
known as the ``hot Neptune
desert'' \citep{SzaboKiss2011, Mazeh2016, OwenLai2018}.
Its origin remains uncertain: possible explanations
include atmospheric escape, tidal disruption, and
differences in planetary formation and migration.
The few planets found within this region
provide tests of these competing explanations.

A particularly informative system is LTT~9779~b,
an ultra-hot Neptune that has retained a substantial
hydrogen-helium atmosphere despite intense irradiation
\citep{Jenkins2020}.
After its initial detection by TESS, transmission spectroscopy
with JWST indicated a metal-rich atmosphere with muted
spectral features consistent with high-altitude clouds \citep{Radica+2024}.
Phase-curve observations have also revealed a remarkably high dayside
albedo and longitudinal variations in reflectivity,
consistent with clouds transported by atmospheric
circulation \citep{Coulombe+2025}.
Such clouds may help the planet retain its atmosphere
by reducing the level of absorbed stellar radiation.

TESS has also found some unexpectedly dense
objects in the hot Neptune desert.
TOI-849\,b has a radius slightly smaller than Neptune's
but its mass is more than twice as large
($\approx$40\,$M_\oplus$),
implying a bulk density of 5.2\,g\,cm$^{-3}$
\citep{Armstrong2020}.
An even more extreme case is
TOI-1853\,b, a supermassive Neptune-sized planet 
with a size comparable to Neptune's and a bulk density approaching 10\,g\,cm$^{-3}$ \citep{Naponiello+2023}.
The implied compositions are dominated by heavy elements.
Their origins are
uncertain, but proposed explanations
include giant planets that
lost most of their gaseous envelopes through
tidal stripping or giant impacts, or
a history of energetic collisions between
protoplanets.

Together with other discoveries, these TESS planets
have prompted renewed theoretical
modeling of the hot Neptune desert. Models of atmospheric
escape have explored how close-in sub-Saturns may
evolve into smaller planets \citep{HallattLee2022},
while other calculations suggest that the remnants
of hot Jupiters undergoing Roche-lobe overflow could
account for some of the planets within the desert
\citep{HallattMillholland2026}.
Consistent with this possibility, the host stars
of planets in the desert have metallicities similar
to those of hot-Jupiter hosts
\citep{VissapragadaBehmard2025}.
The diversity of densities and atmospheric properties
among these planets suggests that more than one
formation or evolutionary pathway may be involved.

\subsection{Hot Terrestrial Planets}

TESS has expanded the sample of strongly irradiated terrestrial
planets, including ultra-short-period planets, defined as
having orbital periods shorter than one day \citep{SanchisOjeda2014}.
Most are small, apparently rocky planets subject
to extreme irradiation and tidal forces.
Among the shortest-period TESS planets are 
HD~20329\,b \citep{Murgas2022},
TOI-1347\,b \citep{Rubenzahl2024},
and TOI-6255\,b (also known as GJ~4256\,b; \citealt{Dai2024}).
The last of these has an orbital period of only
5.7~hours, placing it close to the
Roche limit, where tidal forces are expected
to distort its shape and may eventually
lead to its disruption.

Several other TESS discoveries have become important targets
for studies of terrestrial planet atmospheres.
LHS\,3844\,b is a 1.3\,$R_\oplus$ planet
on an 11-hour orbit, for which
infrared phase-curve observations revealed a large day–night temperature contrast, consistent with an airless surface \citep{Kreidberg2019}.
Similarly, GJ\,367\,b is a sub-Earth-sized planet
on a 7.7-hour orbit with a bulk density of $\approx$10\,g\,cm$^{-3}$ \citep{Lam+2021,Goffo+2023},
and JWST observations of its thermal emission are
consistent with a dark, bare surface \citep{Zhang+2024}.
In contrast, TOI-561\,b has a relatively low bulk
density despite its 11-hour orbit, possibly reflecting
the iron-poor composition of its old, metal-poor
host star \citep{Lacedelli+2021,Weiss+2021,Brinkman+2023}.
For this planet, JWST observations of its thermal emission
are inconsistent with a bare rocky surface and suggest
the presence of a volatile atmosphere
\citep{Teske2025}.
These observations reveal striking differences in
the atmospheric properties of planets exposed to
similarly extreme stellar irradiation.

The category of hot terrestrial planets also includes
planets with longer orbital periods around cool,
low-mass stars. Especially noteworthy 
is LTT\,1445\,A, the nearest M dwarf known to host
transiting planets, at a distance of only 6.9~pc.
TESS revealed two approximately Earth-sized planets
orbiting this member of a hierarchical triple-star
system, with periods of 5.36 and 3.12~days
\citep{Winters+2019,Winters+2022}.
They receive approximately 6 and 12 times
the irradiation received by Earth, respectively.
Follow-up observations with HST established the
terrestrial size and bulk density of the smaller
planet, LTT\,1445\,A\,c \citep{Pass+2023}.
The larger planet, LTT\,1445\,A\,b, has also been
investigated using transmission spectroscopy with
HST and JWST, placing constraints on its atmospheric
properties \citep{Bennett+2025,Batalha+2026}.

\subsection{Temperate Terrestrial and Sub-Neptune Planets}

Although TESS is most sensitive to short-period planets, it has also identified a growing sample of temperate planets orbiting nearby stars, including several Earth-sized planets with radiative equilibrium temperatures comparable to that of the Earth. Most orbit M dwarfs,
for which the habitable zones are close enough to the stars
that multiple transits can be detected by TESS.
These systems are of particular interest as potential targets for atmospheric characterization and, more broadly, for studies of planetary climates and habitability.

The TOI-700 system includes two approximately
Earth-sized planets:
TOI-700 d, within the conservative habitable
zone, and TOI-700 e, within the optimistic
habitable zone \citep{Gilbert2020,Gilbert2023}.\footnote{The ``conservative'' habitable zone is bounded by the theoretical runaway-greenhouse and maximum-greenhouse limits, based on climate models of terrestrial planets.
The ``optimistic'' version,
motivated by evidence that Venus and Mars once supported surface liquid water,
extends these boundaries to the stellar irradiation levels received by Venus about 1~Gyr ago and Mars about 3.8~Gyr ago \citep{Kopparapu+2013}.}
The star’s proximity
to Earth (31\,pc) and low level of magnetic activity make this system favorable for studying terrestrial planets in temperate environments. 
Other promising systems include Gliese 12\,b, 
an Earth-sized planet orbiting a relatively inactive M dwarf
only 12~pc away \citep{Dholakia2024},
and TOI-715\,b,
a $1.6\,R_\oplus$ planet receiving about two-thirds
of Earth's irradiation level \citep{Dransfield2024}.

Another longstanding question is whether some small planets are ``water worlds,'' whose bulk compositions include substantial quantities of water rather than being dominated by rock and iron.
TESS has identified some
water-world candidates,
such as TOI-1452\,b, a 1.7\,$R_\oplus$ planet
whose measured mass and radius are consistent
with a water mass fraction of 20\%, although other interior structures are possible \citep{Cadieux2022}.
Another candidate is TOI-1266\,c, a roughly
2\,$R_\oplus$ planet with a bulk density 
low enough to be consistent with a water-rich
composition \citep{Cloutier+2024, GreklekMcKeon+2025}.
More broadly, a population of water-rich planets has been proposed to explain the distribution of masses and radii among small planets orbiting M dwarfs \citep{LuquePalle2022}. However, identifying water worlds from mass and radius measurements alone is difficult, because rocky planets with hydrogen-rich atmospheres can have similar bulk densities \citep{Rogers+2023}.

Despite the 27-day limitation of a typical observing sector,
TESS can find planets on much longer orbits
by detecting transits observed in widely separated sectors.
An example is TOI-4633\,c, a $3.2\,R_\oplus$ planet
with an orbital period of 272~days, receiving about
1.6 times Earth's irradiation
\citep{Eisner+2024}.
The planet was identified by volunteers participating
in the Planet Hunters TESS citizen-science project.\footnote{Part of the \href{https://www.zooniverse.org/projects}{Zooniverse} online platform for citizen science.}
It orbits a Sun-like star in an eccentric binary
system, making it interesting both as a temperate
sub-Neptune and as a test of planetary orbital
stability in binary systems.

The discovery of temperate planets around relatively
bright stars has also enabled atmospheric studies
with JWST. A well-studied example is TOI-270\,d,
a $2.1\,R_\oplus$ sub-Neptune orbiting a nearby
M dwarf \citep{Guenther+2019}.
JWST transmission spectroscopy revealed
prominent absorption by CH$_4$ and CO$_2$,
with weaker evidence for H$_2$O
\citep{HolmbergMadhusudhan2024,Benneke+2024}.
The observations have been interpreted in terms
of different possible interior structures,
ranging from a deep, well-mixed volatile envelope
to an H$_2$-rich atmosphere overlying an ocean
\citep{Constantinou+2026}.
Although the internal structure remains uncertain,
these observations demonstrate the potential of
TESS discoveries for investigating the compositions
of temperate sub-Neptunes.
 
\subsection{Young Planetary Systems}

Young stars present a challenge for transit surveys:
their strong magnetic activity produces rotational
brightness variations and flares that can obscure
planetary signals. Despite the challenge, TESS
has identified transiting planets around stars
with ages ranging from a few million to several tens of millions of years. These systems offer
a view of planetary evolution while planets are still
contracting, losing their atmospheres, and undergoing
orbital evolution.

One of the best-studied young systems is AU Microscopii,
a nearby 20-Myr-old star hosting at least two transiting planets and a spatially resolved debris disk \citep{Plavchan+2020}.
The nearly edge-on orientations of the planetary orbits
and disk are consistent with a common orbital plane,
a rare constraint on a planetary system's
early architecture.
Likewise, in the DS~Tuc~A system, the orbit of a 5.7\,$R_\oplus$
planet appears closely aligned with the equator of its
$\sim$45-Myr-old host star
\citep{Newton+2019,Zhou+2020}.

An especially remarkable discovery is IRAS~04125+2902\,b,
a Jupiter-sized planet transiting a star only
$\sim$3~Myr old in the Taurus Molecular Cloud
\citep{Barber2024}.
The star retains a transitional protoplanetary disk
and has a distant stellar companion.
While the planet's orbit is viewed nearly edge-on, the
outer disk is inclined by only about $30^\circ$ to
the line of sight.
The origin of this large misalignment remains
unclear, but the system provides an unusual view
of planetary architecture at an age when
protoplanetary disks are still present.

Another notable system
is HIP\,67522, a
$\sim$17-Myr-old star in the Scorpius-Centaurus
association with two known transiting planets
\citep{Rizzuto2020,BarberHIP2024}.
TESS and CHEOPS photometry revealed
a concentration of stellar flares near the
inner planet's transit phase,
interpreted as evidence for magnetic
star-planet interactions that could influence
the evolution of its atmosphere \citep{Ilin2025}.

HIP~67522\,b is part of an emerging picture from studies
of young planetary systems: many of the apparently giant
planets orbiting stars younger than about 100 Myr may be
low-mass planets with extended gaseous envelopes
\citep{Karalis2025}.
JWST transmission spectroscopy of HIP~67522\,b revealed
strong molecular absorption features, from which the authors
inferred a low planetary mass and a mean density
below $0.1\,\mathrm{g\,cm^{-3}}$ \citep{Thao2024}, although a subsequent analysis of
ground-based transmission spectra favored a higher mass
\citep{Lavail2026}.
Atmospheric spectroscopy and transit-timing variations,
the latter measured in part with TESS, have also provided
evidence for remarkably low bulk densities among the planets
in the V1298~Tau system (\citealt{Barat2025,Livingston2026}, although
see \citealt{Damasso2026} for contrary evidence).
These planets may be the progenitors of the abundant
population of close-orbiting sub-Neptunes around mature
stars, offering opportunities to investigate the relative
importance of thermal contraction and atmospheric escape
in shaping the planet population.
The orbital architectures of young planetary systems also appear to differ systematically from those of mature systems, as discussed in Section~\ref{subsec:planet-population-studies}.

Beyond discovering planets around young stars,
TESS measurements of stellar rotation periods have
helped to improve age determinations
\citep[e.g.,][]{Curtis+2019}.
Such measurements extend our ability to investigate
planetary evolution by providing more reliable
ages for previously discovered systems.
Kepler-1627~A\,b is one example: TESS rotation periods,
Gaia astrometry, and spectroscopy showed that its host
star is a 38-Myr-old member of the $\delta$~Lyrae cluster,
making it one of the
youngest planets identified by the original Kepler
mission \citep{Bouma2022}.

\subsection{Unusual Orbital Architectures}

TESS has revealed planetary systems with unusual
configurations, including planets orbiting binary stars,
strongly interacting multiplanet systems, and planets on
highly eccentric orbits. These discoveries provide
opportunities to investigate orbital migration, resonant
capture, and the dynamical evolution of planetary systems.

The first circumbinary planet identified by TESS was
TOI-1338\,b \citep{Kostov+2020}. A second case,
TIC\,172900988\,b, was notable because the planet
transited both components of an
eclipsing binary during a single TESS
sector \citep{Kostov+2021}.
The changing positions of
the stars produce transit timing and duration variations
that can be modeled to determine the masses and orbital
parameters of the stars and the planet.
Another approach is to detect the apsidal precession 
of the binary that is induced by a circumbinary planet;
by applying this technique to TESS data, \cite{Thornton+2026}
identified 27 candidate circumbinary planets.

The giant planet TIC\,241249530\,b has a remarkable
orbit, with a period of 166 days, an eccentricity of 0.94,
and a retrograde orientation relative to the star's rotation
\citep{Gupta+2024}. These properties suggest that the planet is undergoing high-eccentricity tidal migration and might eventually become a hot Jupiter.
At the other end of the continuum between disorderly and orderly
arrangements, HD\,110067 hosts six sub-Neptunes in a delicate
chain of mean-motion resonances \citep{Luque2023_HD110067,LammersWinn2024}.
The star's exceptional brightness ($V=8.4$)
offers opportunities for comparative studies of sub-Neptune atmospheres.

Other systems exhibit measurable gravitational
interactions among planets. TOI-216 contains a warm
Neptune and a warm Jupiter near a 2:1 mean-motion
resonance, with large transit-timing variations that
allowed the planetary masses and orbital properties
to be constrained dynamically \citep{Dawson+2021}.
Likewise, TOI-201
hosts a hot super-Earth, a warm Jupiter,
and an outer brown-dwarf companion on a highly eccentric
orbit. Dynamical modeling predicts that orbital
precession will cause the current configuration,
in which all three companions transit, to end
within approximately 200 years \citep{Mireles+2026}.

\subsection{Population Studies}
\label{subsec:planet-population-studies}

Although TESS was not designed primarily to
measure planet occurrence rates, its extensive sky coverage,
large stellar sample, and relatively homogeneous data quality
have enabled a wide range of population studies that complement those based on Kepler data.

TESS data have been used to investigate how planet occurrence depends on stellar age, mass, and metallicity. 
Surveys of young stars have found evidence
that short-period
Neptune-sized planets are more common at young ages than
among mature main-sequence stars
\citep{David+2021,Fernandes+2023}.
In particular, \citet{Vach+2024} found an excess of
such planets around stars younger than
200~Myr, especially at orbital periods of
approximately 6--12~days.
An independent K2-based study
also found enhanced occurrence around 600--800-Myr-old
stars in Praesepe and the Hyades \citep{Christiansen2023}.
These results suggest that the planet radius distribution
evolves over hundreds of millions of years, potentially
through atmospheric loss and contraction.
In another application, a TESS survey of metal-poor
stars revealed a sharp decline in the occurrence of
short-period super-Earths below
[Fe/H]\,$\approx\,-0.5$, suggesting a possible
metallicity threshold for the formation of these planets
\citep{Boley+2024}.

TESS has provided large, homogeneous samples of hot Jupiters across a wide range of stellar types \citep[e.g.,][]{Rodriguez+2023,Yee+2025}, showing that they are most common around Sun-like stars and are less frequent around both lower- and higher-mass stars \citep{Zhou+2019,BeleznayKunimoto2022, Glusman+2026}.
A systematic search of TESS
data found that $\sim$8\% of hot Jupiters
have nearby transiting companions \citep{Sha+2026}.
The existence of such companions disfavors dynamically
disruptive, high-eccentricity migration for those systems,
providing a constraint on the relative importance
of different hot-Jupiter formation pathways.

Finally, TESS discoveries have enabled investigations
of how planetary system architectures change with age.
Nearby planet pairs have period ratios close to
mean-motion resonances much more frequently in young
systems than in mature systems \citep{Dai+2024}.
This finding is consistent with a scenario in which
convergent migration through protoplanetary disks
establishes resonant configurations that are subsequently
disrupted by dynamical evolution.
Systems such as TOI-1136 and TOI-2076 provide
important examples of young, closely spaced planets
whose orbital configurations can be studied in detail
\citep{Dai+2023, Wang+2026}.

\subsection{Precise Transit Timing}

TESS has become an important resource for precisely measuring
individual transit times and refining orbital ephemerides.
By revisiting planets discovered by earlier surveys,
TESS extends the observational baseline, enabling more
accurate predictions of future transits and searches
for long-term orbital changes
\citep[e.g., ][]{IvshinaWinn2022,KayeAigrain2025,Kokori+2026,Nabbie+2026}.
Accurate ephemerides are particularly important for
scheduling observations with facilities such as JWST.

For planets in dynamically interacting systems,
transit-timing variations (TTVs) provide information
about planetary masses and orbital eccentricities,
sometimes without requiring radial-velocity measurements.
For example, TESS and ground-based observations of TOI-270
revealed 10-minute timing variations,
constraining the masses and eccentricities of its
two outer planets \citep{Kaye+2022}.

Long-term timing measurements can also probe tidal
orbital evolution. Repeated TESS observations have
strengthened the evidence for orbital decay of
WASP-12\,b, whose period is decreasing by about
30~ms~yr$^{-1}$ \citep{Wong+2022}.
In other cases, long-term timing has revealed distant
companions through the light-travel-time effect
\citep[e.g.,][]{Bouma2020, Harre+2023}.
For HAT-P-7\,b, the combination of Kepler
and TESS transit times, together with radial velocities,
revealed evidence for a stellar companion at
approximately 30~AU that may have played a role
in producing the planet's retrograde orbit
\citep{YangSuWinn2025}.
Similarly, transit timing and astrometric measurements
of KELT-20 indicate the presence of a distant
brown-dwarf companion on an orbit that -- unless it used to be
much wider -- would have prevented
the formation of the hot Jupiter beyond the
water-ice line \citep{Yang+2026}.

\subsection{Extremes of Planetary Formation and Evolution}

TESS has revealed planetary systems that challenge
expectations about where planets can form and how
they can survive. These discoveries
include disintegrating rocky bodies, giant planets
around stars where their formation is expected to
be difficult, and planets that have survived
advanced stages of stellar evolution.

BD+05\,4868\,A\,b displays variable
transit depths and shapes, interpreted as a disintegrating
rocky body shedding material into an extended cloud (\citealt{Hon+2025}; see the bottom panel of Figure~\ref{fig:PlanetGallery}).
The host star is about 100 times brighter
than those of the three previously identified
cases of disintegrating planets.
Thus, the TESS system is much
more favorable for spectroscopic studies
of the escaping material, potentially providing
information about the composition of a rocky
planetary interior.

Disintegrating small bodies have long been suspected
to exist in the young debris-disk system $\beta$~Pictoris, based on transient spectroscopic absorption features \citep{Ferlet1987}. 
These features, most prominently in the Ca II H and K lines, were interpreted as the signatures of ``falling evaporating bodies'' or exocomets.
TESS provided direct photometric evidence for
the dusty tails of these objects by detecting
asymmetric, aperiodic dimming events consistent
with exocomet transits \citep{Zieba+2019}.
Subsequent analysis of TESS observations identified
dozens of such events and inferred a power-law
distribution of exocomet sizes similar to that
of Solar System comets
\citep{LecavelierDesEtangs+2022}.

TESS has also revealed giant planets in
environments where their formation was expected to be unlikely. 
For example, TOI-7169\,b is a hot Jupiter orbiting a star with an unusually low metallicity, [Fe/H]~$=-0.72$ \citep{Simon+2026}.
Because giant-planet occurrence increases strongly
with stellar metallicity, this discovery provides
an opportunity to investigate planet formation
under conditions of low heavy-element abundance.
Another stress test for planet formation
is furnished by TOI-6894\,b, a Saturn-sized planet transiting a star with a mass of only 0.21\,$M_\odot$ \citep{Bryant+2025}. 
Giant planets are expected to be rare around
such low-mass stars because their protoplanetary disks
 contain smaller reservoirs of material for planet formation.

Finally, TESS has identified planets in systems that probe the
survival of planets throughout stellar evolution. The detection of a transiting giant planet around the white dwarf WD\,1856+534 demonstrates that planets can somehow survive the
red-giant phase of their host stars and attain
very close orbits \citep{Vanderburg+2020}.
An equally puzzling case is 8~Ursae~Minoris,
whose evolutionary state 
was established through TESS asteroseismology \citep{Hon+2023}.
The star is undergoing core helium burning,
implying that it has already passed through a
phase during which standard stellar evolution
models predict it would have expanded beyond
the orbit of its known giant planet.
One possible explanation is that the planet once orbited a close pair of stars that later merged, a scenario in which the
helium-burning merger product was never large enough
to destroy the planet.

\begin{figure*}% [H!]
\centerline{\includegraphics[width=0.8\textwidth]{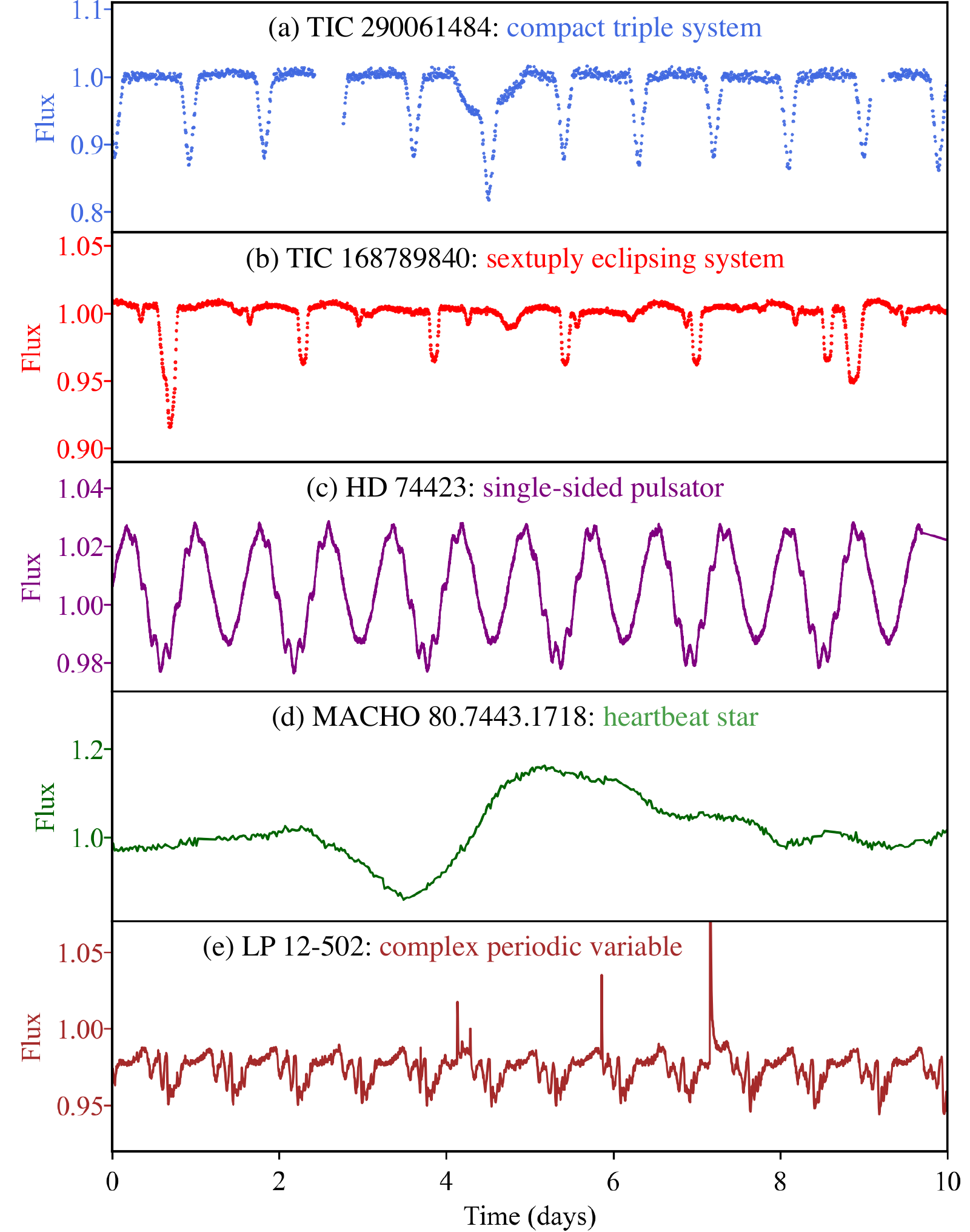}}
\caption{
A gallery of TESS light curves illustrating the diversity
of stellar variability.
Each panel shows ten days of observations, with an
independent time origin and flux normalization.
{\bf (a)} TIC~290061484, a compact triple system
consisting of an eclipsing binary with a 1.79-day
period and a third star orbiting every 24.5 days.
The regularly spaced eclipses of the inner binary
are interrupted by additional, unusually shaped
eclipses involving the third star
\citep{Kostov+2024}.
{\bf (b)} TIC~168789840, a system of six stars
arranged into three eclipsing binaries, with orbital
periods of 1.31, 1.57, and 8.22 days.
The superposition of their eclipses produces the
complex light curve \citep{Powell+2021}.
{\bf (c)} HD~74423, a close binary exhibiting
ellipsoidal brightness variations that repeat twice
per 1.58-day orbit.
The rapid stellar pulsations are conspicuous during
alternate cycles and nearly absent during the
intervening cycles, suggesting that they are
concentrated on one hemisphere of the tidally
distorted star \citep{Handler+2020}.
{\bf (d)} MACHO~80.7443.1718, a 32.8-day
eccentric binary
in the Large Magellanic Cloud.
The dramatic brightness variation occurs near
periastron, when tidal distortion of the stars
is strongest, and is accompanied by tidally
excited oscillations \citep{Jayasinghe+2021}.
{\bf (e)} LP~12-502, a young, rapidly rotating
star exhibiting complex periodic variations
with multiple narrow dips per rotation cycle,
attributed to material trapped in the
stellar magnetic field.
The sharp upward spikes are stellar flares
\citep{Bouma+2024}.
Note the different vertical scales.
\label{fig:StarGallery}
}
\end{figure*}

\section{Stellar Astrophysics}
\label{sec:Stellar Astrophysics}

TESS has become a major resource for stellar astrophysics,
providing precise time-series photometry of stars spanning much
of the Hertzsprung-Russell diagram.
TESS observations have been used to
measure stellar oscillations, rotation, and magnetic
activity; investigate binary-star interactions; and identify
unusual forms of stellar variability. The large and
relatively homogeneous dataset also supports studies
of stellar populations and Galactic structure.
Figure~\ref{fig:StarGallery} illustrates some of
the variety of stellar light curves recorded
by TESS, including multiple-star eclipses, tidal
interactions, stellar pulsations, and unusual
rotational variability.

\subsection{Asteroseismology}

\begin{figure*}% [H!]
\centerline{\includegraphics[width=0.8\textwidth]{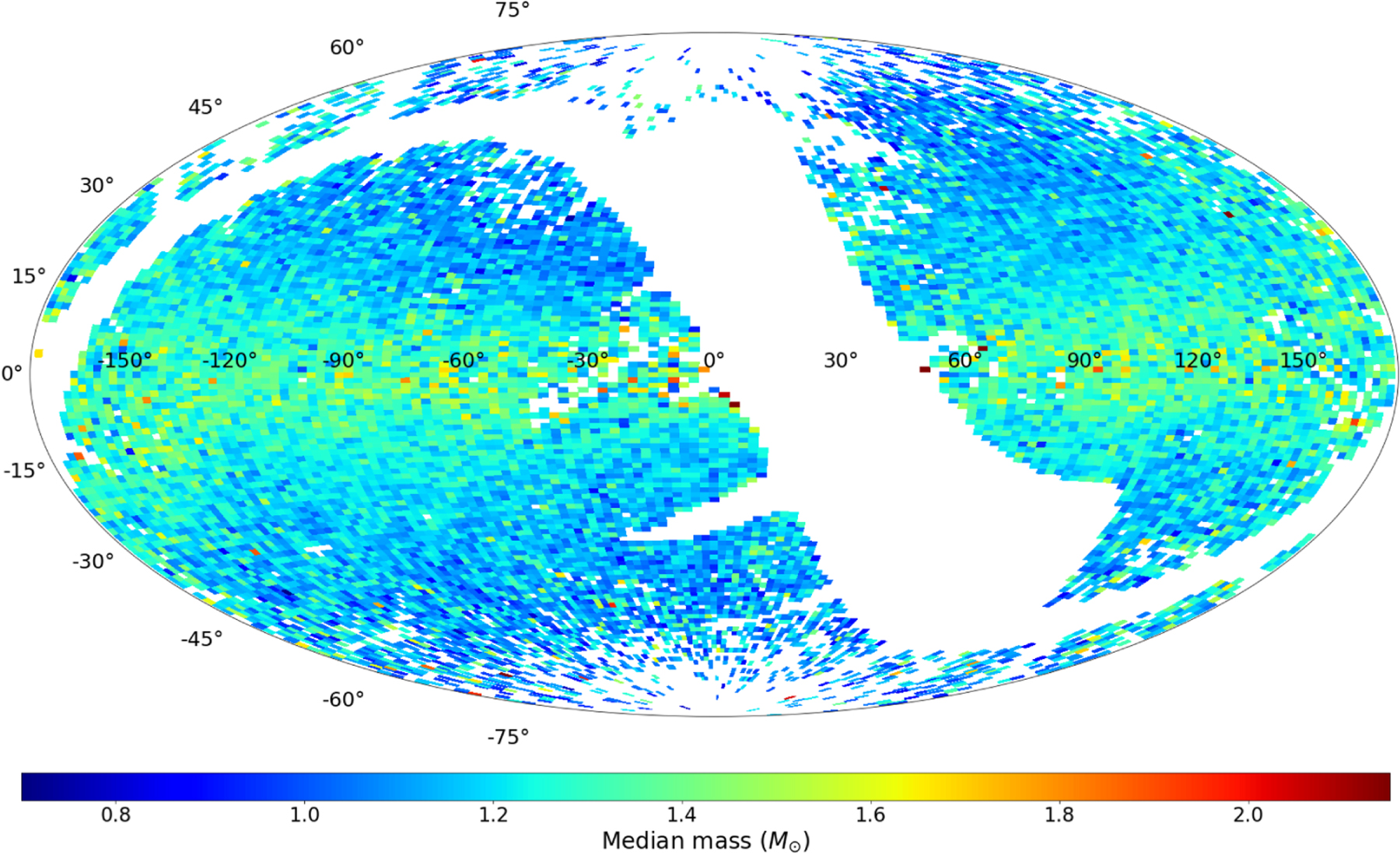}}
\caption{
An all-sky map of stellar masses
obtained by combining TESS measurements
of stellar oscillations with radii derived from Gaia
parallaxes and photometric observations.
The map is shown in Galactic coordinates, with color
indicating the median mass of oscillating red giants
in each spatial bin.
Higher-mass stars, which are generally younger, are
concentrated toward the Galactic plane, while
lower-mass, older stars are more prevalent at
high Galactic latitudes.
The underlying survey identified more than 158{,}000
oscillating red giants, demonstrating the potential
of TESS for studies of Galactic stellar populations.
Reproduced from Figure 12 of \cite{Hon+2021}.
\label{fig:MassMap}
}
\end{figure*}

Asteroseismology is one of the most productive applications of TESS data, providing information about stellar interiors through measurements of oscillation frequencies \citep{Kurtz2022}.
An early TESS-based study identified
more than 150{,}000 oscillating red giants, approximately
an order of magnitude more than had been previously identified
\citep{Hon+2021}.
Combined with Gaia astrometry, these measurements
provide estimates of stellar masses and evolutionary
states across much of the sky (Figure~\ref{fig:MassMap}),
allowing investigations
of Galactic stellar populations and their formation
histories \citep{Chaplin+2020,Miglio+2021,Stello+2022,Sreenivas+2026}.

TESS has also detected solar-like oscillations in hundreds of subgiants and dozens of main-sequence stars, including many bright stars for which
high-resolution spectroscopy, interferometry, and precise
astrometry are available \citep{Hatt+2023,Lund+2025}.
The combination of these observations allows independent determinations
of stellar properties to be compared and combined,
providing tests of stellar evolutionary models.

An application with direct implications for exoplanet
science concerns the masses of evolved planet-hosting
stars, particularly the subgiants and low-luminosity
giants originally interpreted as descendants of
intermediate-mass, A-type main-sequence stars
\citep{Johnson+2010}.
The relatively high occurrence of Doppler-detected
giant planets around these ``retired A stars'' was
taken as evidence for a strong dependence of
giant-planet occurrence on stellar mass.
Subsequent work questioned whether the stellar
masses had been overestimated
\citep{Lloyd2013,SchlaufmanWinn2013}.
Asteroseismic measurements from TESS, building on
earlier Kepler studies, have established
systematic differences between spectroscopic and
asteroseismic mass estimates that increase with
stellar mass \citep{Malla+2024}.
Some evidence remains that giant-planet occurrence increases with stellar mass, although the strength and functional form of this dependence remain uncertain.

TESS has also expanded the samples of pulsating
stars on the upper main sequence.
Surveys of A- and F-type stars have identified
thousands of $\delta$~Scuti and $\gamma$~Doradus
variables \citep{Gootkin+2024, Hey+2026} and revealed discrepancies between the
observed distributions of pulsators and the
predictions of stellar pulsation models
\citep{Balona+2020}.
In young $\delta$~Scuti stars, the discovery of
regularly spaced oscillation frequencies has
allowed individual modes to be identified and
compared with stellar models \citep{Bedding+2020}.
This, in turn, has enabled the first applications of A-star asteroseismology for precise age determinations
of young moving groups and clusters \citep[e.g.,][]{Murphy+2021}.

For more massive O- and B-type stars, TESS has
revealed widespread stochastic, low-frequency
variability, commonly interpreted as evidence
for internal gravity waves excited by convection
\citep{Bowman+2020}.
These fluctuations provide rare observational probes of internal mixing processes in massive stars, which play a central role in determining their lifetimes, chemical evolution, and endpoints as neutron stars and black holes.
Detailed modeling of selected
pulsators has provided constraints on convective
core sizes and internal rotation
\citep{Burssens+2023}.
At the other end of stellar evolution, TESS has
observed pulsating white dwarfs, hot subdwarfs,
and pre-white-dwarf stars, whose oscillations probe
the structure and evolution of compact stellar
remnants \citep{Bell+2019,Baran+2021,Uzundag+2022}.

\subsection{Stellar Rotation, Magnetic Activity, and Populations}

TESS light curves provide measurements of stellar
rotation through the periodic brightness variations
caused by starspots and other surface features.
Large catalogs of rotation periods now encompass
stars across much of the sky, including members
of clusters, moving groups, and stellar streams
\citep{Colman+2024, Claytor+2024, Boyle+2026}.
These measurements enable studies of the dependence
of rotation on stellar mass and age, and provide
a means of identifying populations of stars with
common formation histories.

TESS rotation period measurements have been used
to anchor our knowledge of the rotational evolution
of Sun-like stars as they approach the zero-age main sequence,
the phase when spin-up due to contraction
gives way to spin-down due to magnetic winds \citep{Douglas+2024}.
Rotation measurements have also clarified the ages
and spatial extent of nearby stellar populations.
They showed that the Pisces--Eridanus stream is
approximately 120 Myr old, much younger than
initially estimated \citep{Curtis+2019}.
More recently, TESS rotation periods helped establish
that the Pleiades are part of a much larger,
approximately coeval stellar complex extending over
hundreds of parsecs \citep{BoyleBoumaMann2025}.
Similar analyses of TESS rotation period measurements
have investigated membership, age,
and dynamical evolution in
well-known clusters such as
Praesepe, Coma Berenices, and alpha Per,
as well as newly recognized associations
such as ``Group X'' \citep{McDivitt+2022, Agueros+2025, BoyleBouma2023, Messina+2022}.

TESS has observed hundreds of thousands of stellar flares,
supporting population-level analyses of flaring frequency
and energy as a function of 
stellar mass, rotation, and age \citep{Guenther+2020,Feinstein+2022,Feinstein+2024,Lin2024_flares}.
These measurements probe stellar magnetic activity
and the radiation environments experienced by
close-in exoplanets.
Coordinated observations with facilities such as
Swift, HST, and XMM-Newton have
complemented the TESS optical measurements by
providing information about flare emission at
other wavelengths \citep{Paudel+2021}.

\subsection{Binary Stars and Substellar Companions}

TESS has expanded the samples of eclipsing
binary stars available for studies of stellar
structure and evolution.
Published catalogs include tens of
thousands of vetted eclipsing binaries, many of them
previously unknown \citep{Prsa+2022, IJspeert+2024, Kostov+2025, Oddo+2026},
including the naked-eye system $\alpha$ Draconis 
(Thuban; \citealt{Bedding+2019, Hey+2022}).

For suitable eclipsing binaries, combined photometry
and spectroscopy yield stellar masses and radii
that can be compared with evolutionary models
\citep[e.g.,][]{Southworth2020}.
Larger TESS samples also permit statistical studies
of tidal synchronization, orbital circularization,
and the occurrence of tertiary companions
\citep{Green+2023, IJspeert+2024}.
These studies constrain the efficiency of tidal dissipation (often parameterized by $Q$ or viscous timescales), the timescales for spin–orbit synchronization and orbital circularization as functions of stellar mass and evolutionary state, and the frequency and dynamical influence of tertiary companions, which can drive eccentricity excitation and alter binary evolution pathways.

Especially strong tidal interactions are on display in
``heartbeat'' binaries. These are close eccentric binaries
that show brightness
variations near periastron, where tidal distortion
is strong and stellar oscillations are readily excited.
The TESS sample of heartbeat binaries
has enabled studies of tidal excitation,
synchronization, and orbital evolution
\citep{Kolaczek-Symanski+2021,Callahan+2025}.
Other systems exhibit tidally modified pulsations,
including ``single-sided pulsators,'' whose
oscillation amplitudes are concentrated toward
one side of a star and vary with orbital phase
\citep{Handler+2020,Kurtz+2020,Rappaport+2021,Fuller+2020,Li_Min-Yu+2024}.

Brown dwarfs occupy the mass range between
giant planets and the lowest-mass hydrogen-burning
stars. Electron degeneracy pressure causes brown-dwarf
radii to depend only weakly on mass, while cooling
and contraction produce an age dependence.
Measurements of masses, radii, and host-star
properties in transiting systems provide empirical
tests of these evolutionary predictions, particularly
when the ages of the systems can be independently
constrained. Most of the known transiting brown
dwarfs were discovered using TESS data \citep[e.g.,][]{Carmichael+2021, Vowell+2025, Subjak+2026}.
Recent comparisons with evolutionary models have
found that the measured radii are, on average,
larger than predicted by roughly 5--15\%, depending
on the sample and models used
\citep{Beatty2026, Mehrotra+2026}.
The discrepancy may reflect shortcomings in the
treatment of atmospheric boundary conditions
and cooling.

\subsection{Unusual Variable Stars}

Some of the most surprising TESS light curves
challenge established ideas about stellar variability.
One example is HD~60435, a rapidly oscillating Ap star
whose pulsations ceased over a five-year span
of TESS observations \citep{Kurtz+2025}.
Some young, rapidly rotating stars have presented a different puzzle by displaying complex periodic variations
possibly associated with magnetically confined
circumstellar material \citep{Stauffer+2021, Bouma+2024}.
Even familiar classes of variable stars have offered
surprises: observations of the classical Cepheid
$\beta$~Doradus revealed cycle-to-cycle changes,
while studies of other Cepheids identified subtle
variations in pulsation amplitudes and periods
\citep{Plachy+2021}.

The large scale of the TESS dataset has also motivated the
development of automated methods for identifying
and classifying variable stars.
Machine-learning analyses have produced catalogs
containing tens of thousands of pulsating stars,
eclipsing binaries, rotational variables, and other
types of variable stars
\citep{Gao+2025,Wang+2025}.
Such classifications support both population studies
of established variability classes and searches
for uncommon or previously unrecognized phenomena.

\section{Optical Transients}
\label{sec:Optical Transients}

The wide field of view and nearly continuous
observations of TESS have made it a useful facility
for optical time-domain astronomy.
Because the spacecraft records full-frame images
throughout its observing sectors, it often captures
the beginnings of transient events before their
discovery by ground-based surveys.
These observations are especially valuable for
studying the early evolution of explosive and
accretion-powered phenomena, when the light curves
can provide information about the progenitor
systems and the onset of energy release.
The exploitation of these observations has been
facilitated by community-developed software
\citep[e.g.,][]{RiddenHarper2021,SmithSartori2023}.
These resources have supported investigations
of supernovae, gamma-ray bursts, tidal disruption
events, active galactic nuclei, and accreting
binary systems.

\subsection{Supernovae and Early-Time Explosion Physics}

\begin{figure*}% [H!]
\centerline{\includegraphics[width=0.7\textwidth]{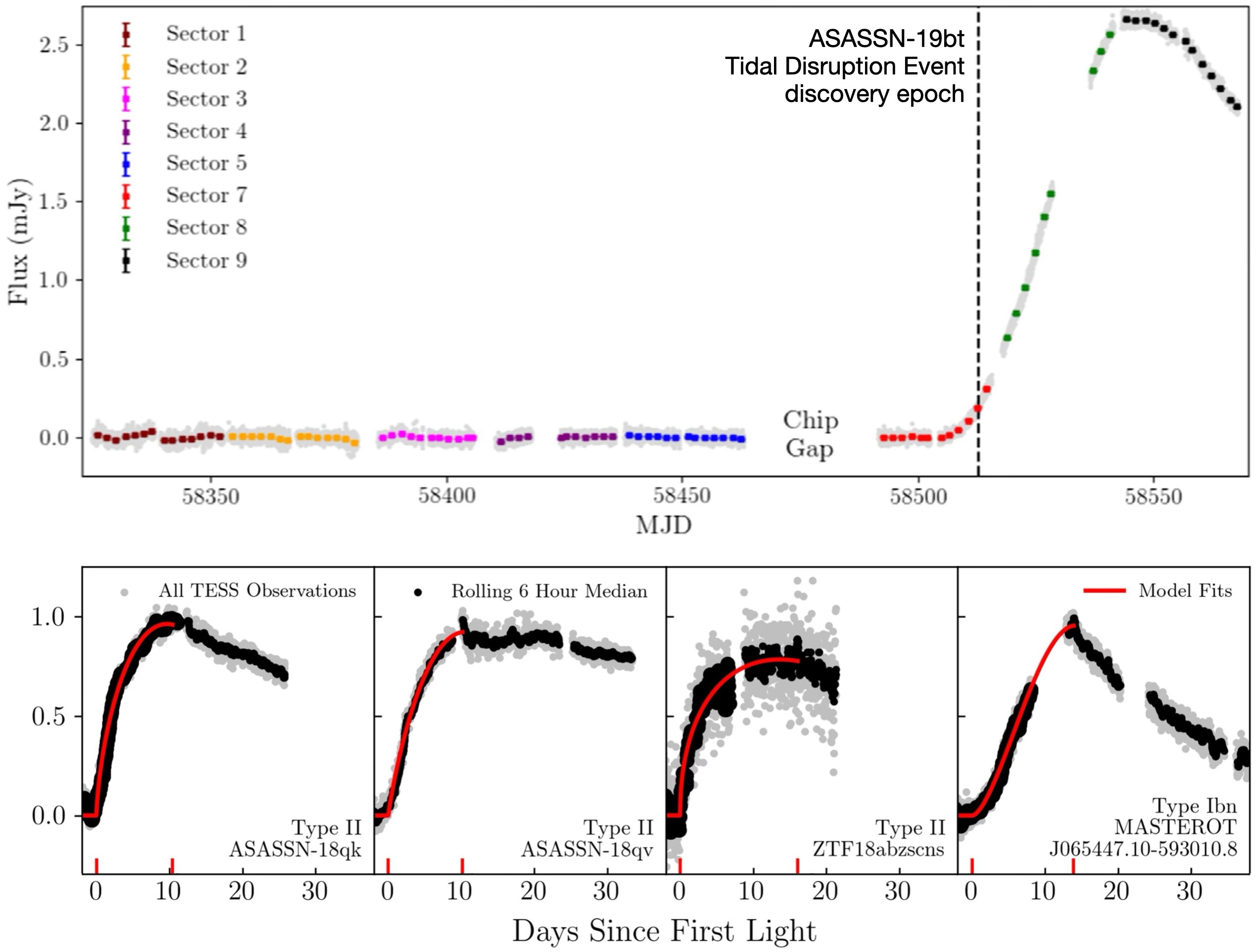}}
\caption{
Early-time transient light curves observed by TESS. 
(Top) Light curve of the tidal disruption event ASASSN-19bt, illustrating TESS’s ability to capture the rise of a transient prior to its ground-based discovery \citep{Holoien+2019}. The vertical dashed line marks the discovery epoch. 
(Bottom) A sample of early-time light curves for core-collapse and stripped-envelope supernovae observed by TESS \citep{Vallely2021}. The high cadence and continuous coverage reveal diversity in rise times and peak shapes, which encode information about progenitor structure and circumstellar material. 
\label{fig:TESS TDE and SNe}
}
\end{figure*}

TESS has obtained early-time light curves for hundreds of supernovae.
These data reveal the initial rise of the light
curve and, in favorable cases, the cooling of
shock-heated material following the explosion.
The shape and duration of this emission depend
on the progenitor's structure and its immediate
circumstellar environment (Figure~\ref{fig:TESS TDE and SNe}).

An early study of 20 core-collapse supernovae revealed significant diversity in their rise times and early luminosity evolution
\citep{Vallely2021}. The analysis also found a possible collective
signature of shock breakout, although individual
events did not show unambiguous detections.
TESS observations of the Type II
supernova SN~2020fqv, combined with rapid ultraviolet
spectroscopy from HST and ground-based
observations, provided evidence for 
circumstellar material close to the progenitor,
indicating enhanced mass loss during its final
years \citep{Tinyanont+2022}.
For the Type IIb supernova SN~2021zby,
TESS captured a prominent early shock-cooling peak.
Modeling these observations together with
multi-band photometry constrained the mass and
extent of the progenitor's hydrogen-rich envelope
\citep{Wang+2023zby}.

TESS has also enabled statistical studies of
the early light curves of Type Ia supernovae,
whose progenitor systems and explosion
mechanisms remain uncertain.
A study of 307 Type Ia supernova light curves
from the mission's first four years characterized
their rise times and searched for excess emission
that might arise from interactions between the
ejecta and a companion star
\citep{Fausnaugh+2023}.
Such excesses are occasionally observed, but
their physical interpretation is not always
straightforward. For example, SN~2023bee
exhibited a conspicuous early flux excess in
TESS and ultraviolet observations, but neither
companion interaction nor several alternative
models satisfactorily reproduced all the data
\citep{Wang+2024bee}.

\subsection{Gamma-Ray Bursts and Relativistic Explosions}
\label{subsec:grbs}

TESS has provided optical observations of
several gamma-ray bursts (GRBs), sometimes
beginning before the high-energy trigger and
continuing through the early afterglow
\citep{Jayaraman+2024a,
Roxburgh+2024,
Jayaraman+2025}.
Unlike ground-based observations initiated
in response to a GRB alert, TESS photometry
can capture prompt optical emission without
the delay associated with telescope
repointing. Its observations can therefore
help distinguish the prompt emission from
the subsequent afterglow.

\begin{figure}% [H!]
\centerline{\includegraphics[width=0.5\textwidth]{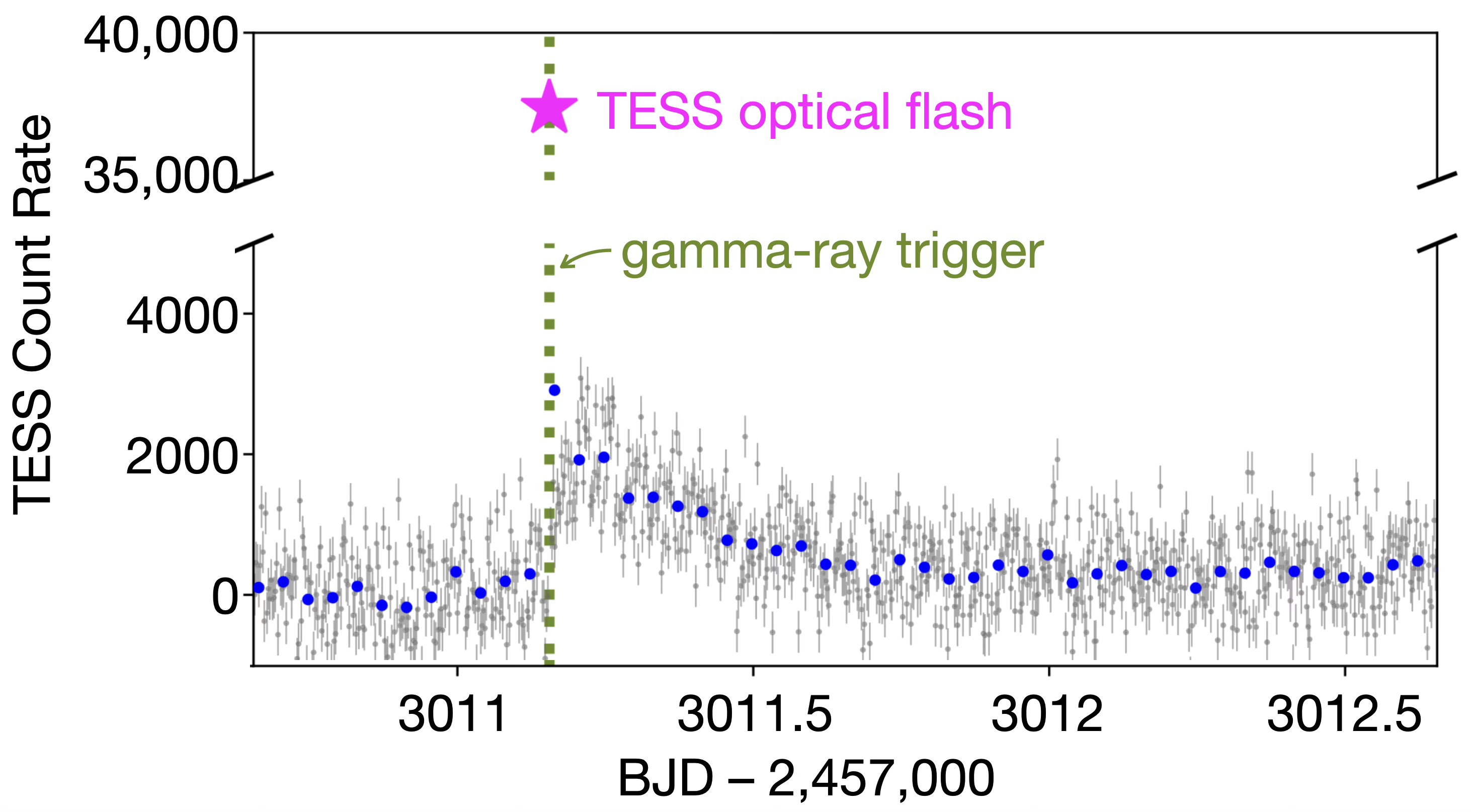}}
\caption{
Light curve of the optical counterpart of gamma-ray burst GRB\,230307A, which was associated with an infrared kilonova \citep{Levan+2024}. The vertical dashed line marks the time of the gamma-ray trigger detected by \textit{Fermi}. TESS captured a prompt optical flash coincident with the high-energy emission, followed by the rise and decline of the optical afterglow over the subsequent $\sim$12 hours. The broken $y$-axis allows the bright, short-lived flash and the lower-amplitude afterglow to fit
in a single view.
\label{fig:GRB230307A}
}
\end{figure}

GRB~230307A was 
an exceptionally bright gamma-ray burst
associated with an infrared kilonova
\citep{Levan+2024}.
TESS recorded a bright optical flash coincident
with the gamma-ray emission in a single
200~s full-frame image, followed by
a much fainter optical component that rose
and declined over approximately 12 hours
(Figure~~\ref{fig:GRB230307A}; \citealt{Fausnaugh2023GRB}).
These two components probe different stages
of the relativistic outflow and its interaction
with the surrounding material.

TESS has also contributed to the study of
rapid optical transients without detected
gamma-ray counterparts, such as AT2019pim,
whose light curve rose to peak
brightness in approximately two hours.
Combined optical, X-ray, and radio
observations identified it as the afterglow
of a relativistic explosion without a
detected GRB \citep{Perley+2025}.
Possible explanations include an outflow
with a relatively low Lorentz factor or
a structured relativistic jet viewed away
from its most strongly beamed component.

\subsection{Tidal Disruption Events}

TESS has provided observations
of the early phases of 
tidal disruption events (TDEs), in which
a star is torn apart by the tidal forces
of a massive black hole.
The first example was ASASSN-19bt,
which occurred near the southern ecliptic pole
and was observed by TESS from more than
eight days before its ground-based discovery
\citep{Holoien+2019}.
During the first two weeks of brightening,
its optical flux increased approximately as
$(t-t_0)^2$, where $t_0$ represents the
inferred onset of the outburst.
This early coverage established the
beginning of the event and, together with
ultraviolet and X-ray observations, provided
information about the evolution of the
emitting region (Figure~\ref{fig:TESS TDE and SNe}).

TESS also observed unusual repeating
nuclear transients that may be related
to stellar tidal disruption.
For example, ASASSN-14ko, in the galaxy
ESO~253-G003, produces optical outbursts
at intervals of approximately 114 days.
TESS measured the rise and decline of one
such outburst, which has been interpreted
as a possible episode of partial tidal
disruption of a star on a bound orbit
\citep{Payne+2021}.
Although the mechanism remains uncertain,
the combination of high-cadence photometry
and a predictable recurrence time makes this system a valuable target for multi-wavelength investigations. Along similar lines, AT2022dbl has been claimed as a TDE with two outbursts related to periastron passage, based on TESS and supporting multiwavelength data
\citep{Hinkle+2024arXiv241215326H, Makrygianni+2025}.

Finally, TESS has been used to investigate unusual nuclear transients that show large flux changes similar to TDEs but do not match typical models
\cite[e.g.,][]{Trakhtenbrot+2019}.
These large-amplitude variations are poorly understood but could be related to TDEs or changing-look AGN. These objects are sometimes called Ambiguous Nuclear Transients (ANTs). TESS captured the beginning of the ANT in ASASSN-20hx
\citep{Hinkle+2022}, and revealed low-level AGN activity in ASASSN-18el before the primary nuclear transient \citep{Hinkle+2023}.

\subsection{Active Galactic Nuclei}

TESS has also been used to investigate
optical variability in active galactic
nuclei (AGN) on timescales of hours to
weeks. Such observations probe variability
associated with accretion onto massive
black holes and, in radio-loud systems,
with relativistic jets.
For example, the characteristic timescale of AGN optical variability correlates with black hole mass. Previously established for quasars with black hole masses of approximately $10^7$--$10^9\,M_\odot$,
this relationship was extended by TESS observations of the dwarf Seyfert galaxy NGC 4395 to a black hole mass of approximately
$10^5\,M_\odot$ \citep{Burke+2020}.

Analyses of TESS observations of blazars,
including the archetypical blazar BL~Lacertae,
have revealed
tentative quasi-periodic variations on
timescales of a few days
\citep{Weaver+2020, Tripathi+2024}.
Possible explanations involve instabilities
or changing structures in relativistic jets,
although distinguishing genuine periodicity
from stochastic variability remains
challenging.

The high cadence and extensive sky coverage
of TESS have enabled searches for AGN
through their optical variability.
Such searches may reveal accreting massive
black holes that are difficult to identify
through conventional spectroscopic or
multi-wavelength selection methods.
For example, a survey of several TESS
sectors identified 29 AGN candidates,
including objects in low-mass galaxies
\citep{Treiber+2023}.

\subsection{Compact Binaries and Accreting Systems}

TESS observations have provided detailed
light curves of accretion-driven variability
in compact binary systems.
These include AM~CVn binaries, in which
helium-rich material is transferred between
two compact stars, usually white dwarfs.
The systems are of interest both as possible
progenitors of thermonuclear explosions and
as sources of low-frequency gravitational
waves. A systematic study of nine outbursting
AM~CVn systems with TESS revealed short
normal outbursts, precursors, and complex
sequences of rebrightenings that are
difficult to resolve with sparsely
sampled ground-based observations
\citep{PichardoMarcano+2021}.
TESS also enabled the discovery of
TIC~378898110, one of the brightest
known AM~CVn systems, with a prominent
photometric period of approximately
23 minutes \citep{Green+2024}.
These observations provide tests of
accretion-disk instability models and
help identify potential gravitational-wave
sources.

TESS has captured the onset of
outbursts in some X-ray binaries.
For example, observations of AT2019wey,
a black-hole X-ray binary, began before
its optical brightening and continued
through the early rise at 30-minute
cadence \citep{Jusino+2026}.
The resulting light curve established
the onset and shape of the optical
outburst and allowed comparison with
the early X-ray emission, providing
information about the development of
the accretion instability.

Across these diverse phenomena, the
principal contribution of TESS is
its ability to provide sustained optical
monitoring without waiting for an external
discovery or trigger.
Combined with spectroscopy and observations
at other wavelengths, these light curves
help establish the sequence of physical
events during explosions, accretion
outbursts, and other rapidly evolving
phenomena.

\section{Solar System Science}
\label{sec:Solar System Science}

TESS's full-frame images capture numerous
objects in the Solar System, including asteroids and
comets. Repeated imaging over intervals of weeks
provides opportunities to measure their rotational
variability, investigate transient activity, and
search archival data for faint objects.
These applications require specialized processing
to account for the motion of objects across the
detector, but take advantage of the same continuous
observing strategy that makes TESS valuable for
exoplanet and stellar astrophysics.

\subsection{Asteroids}

The brightness variations of asteroids are primarily
caused by rotation, which changes the projected area
and illuminated surface visible to the observer.
Their light curves provide measurements of rotation
periods and amplitudes, which can be used to
investigate asteroid shapes, spin distributions,
and collisional evolution \citep{Warner2009}.
Continuous TESS observations are
valuable for determining periods that are difficult
to recover from ground-based data with regular
day-night interruptions \citep{Pal+2018}.

\begin{figure}% [H!]
\centerline{\includegraphics[width=0.5\textwidth]{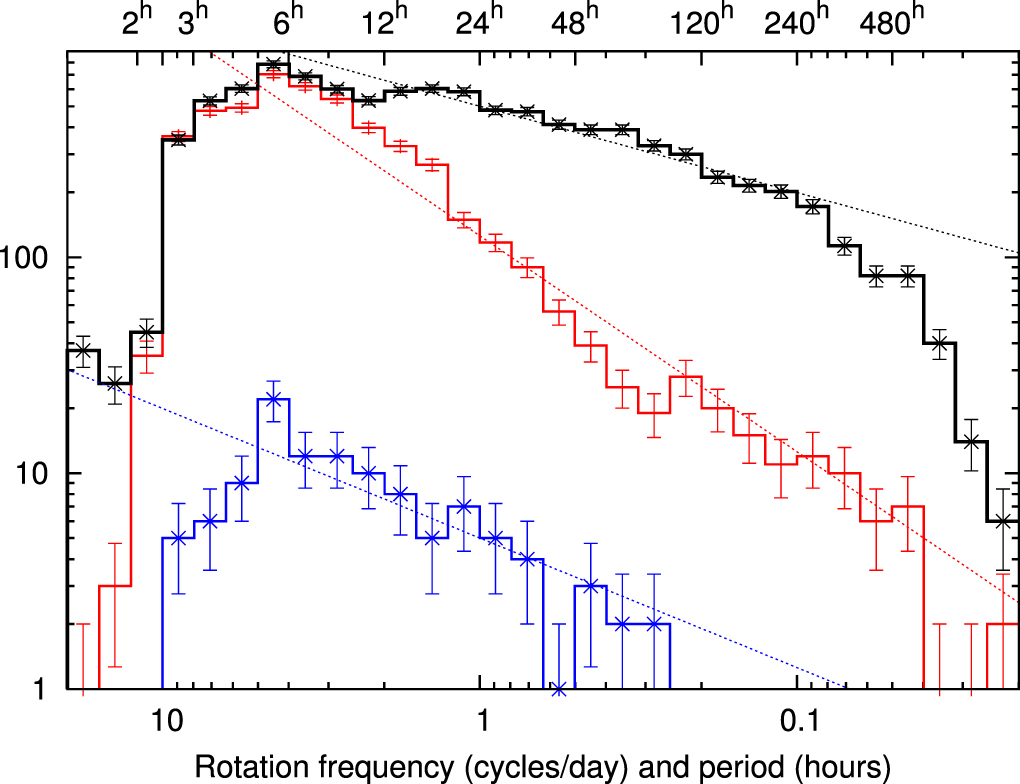}}
\caption{Rotation periods of asteroids measured by TESS,
compared with results from earlier surveys
\citep[reproduced from Figure 7 of][]{Pal+2020}.
The distributions are based on TESS light
curves (black), the
ground-based Asteroid Lightcurve Database (red),
and Kepler/K2 (blue).
The TESS sample includes numerous slowly rotating asteroids, particularly those with periods longer than about 10 hours, which are difficult to characterize from observations interrupted by the day–night cycle.
\label{fig:AsteroidRotationPeriods}
}
\end{figure}

An early analysis of TESS full-frame images
produced a homogeneous catalog
of 9{,}912 light curves of main-belt asteroids
and Jovian Trojans \citep{Pal+2020}.
As illustrated in Figure~\ref{fig:AsteroidRotationPeriods},
the TESS sample includes many slowly rotating
asteroids that were underrepresented in
ground-based surveys.
Subsequent analyses have expanded the available
sample. For example, \citet{VavilovCarry2025}
obtained rotation periods with better than 10\%
precision for 4{,}521 asteroids, using methods
designed to identify aliases and unreliable
period determinations.
These measurements enable statistical
investigations of the relationships among
rotation period, light-curve amplitude, size,
and asteroid taxonomic class.

TESS photometry has contributed to studies
of asteroid phase curves, which describe the
dependence of brightness on the angle between
the Sun, asteroid, and observer.
Of special interest is the opposition surge:
an extra brightening at small phase angles caused by coherent backscattering and shadow hiding.
Because TESS generally points near the anti-solar direction,
it tends to observe asteroids at
relatively small phase angles, over too narrow
a range to characterize the opposition
surge independently.
By combining TESS light curves with observations
from Gaia and ground-based surveys, it is
possible to separate rotational variability
from changes associated with viewing geometry.
Such analyses have been used to investigate
the relationship between asteroid phase curves
and their spectral properties \citep{Hapke+2012, Murray+2025}.

\subsection{Comets and Outbursts}

The nearly continuous observations provided by TESS
are well suited to investigating cometary activity,
particularly sudden outbursts that might otherwise
be missed or that would be sparsely sampled
by ground-based observations.

\begin{figure}% [H!]
\centerline{\includegraphics[width=0.5\textwidth]{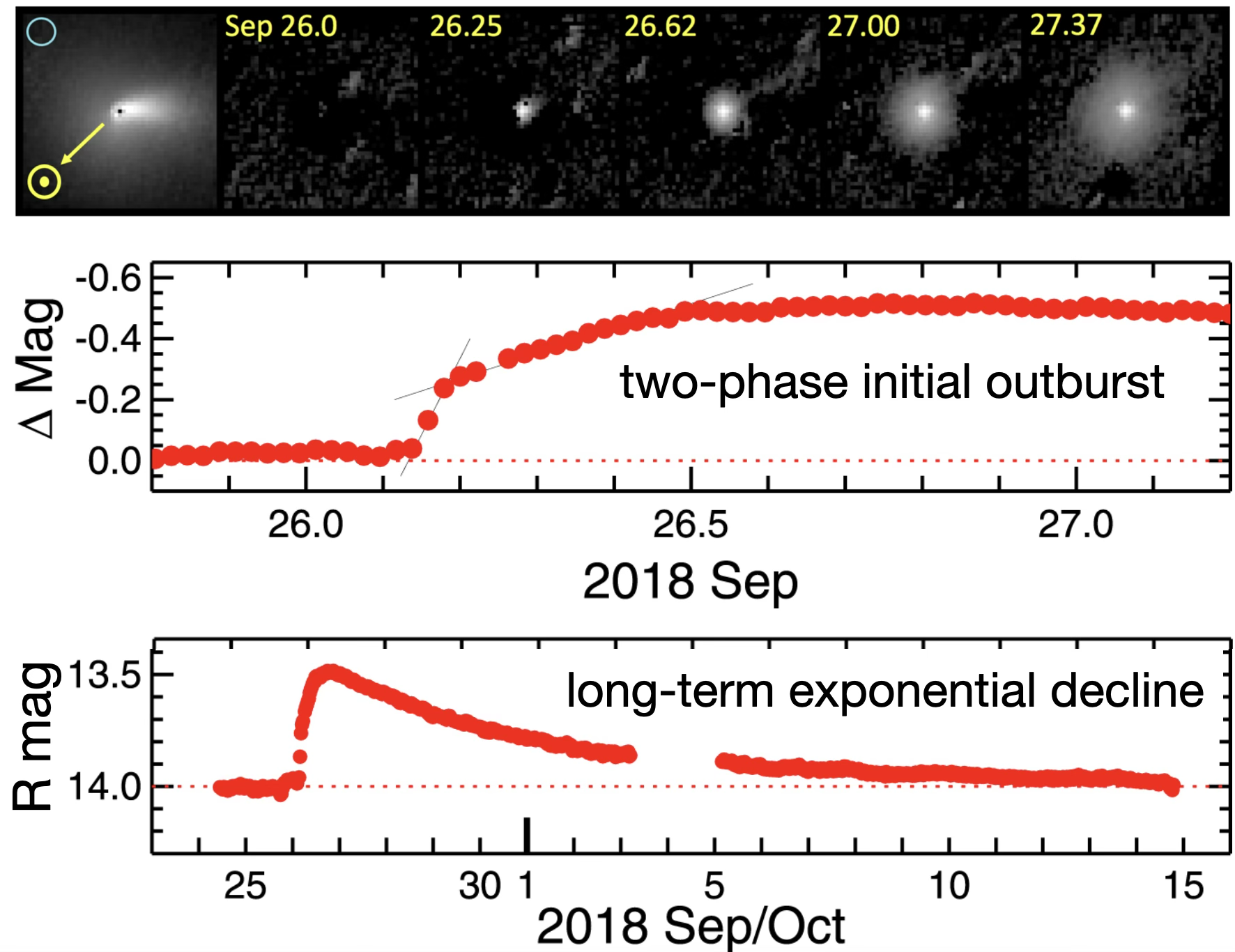}}
\caption{TESS observations of Comet 46P/Wirtanen during an outburst \citep{Farnham+2019}. 
(Top) Sequence of images showing the evolution of the coma; the leftmost panel shows the pre-outburst morphology. 
(Middle) High-cadence light curve during the first $\sim$1.5 days.
The initial rapid brightening was followed by a slower increase, consistent with an impulsive release of material and subsequent expansion of the dusty coma.
(Bottom) Longer-term photometric evolution over several weeks, showing a gradual decline as the ejecta disperse. 
The continuous TESS coverage resolves both the short-timescale onset and the long-timescale decay of the event. 
\label{fig:TESS Comet}
}
\end{figure}

Comet 46P/Wirtanen underwent an outburst on
2018 September 26 while under TESS surveillance
\citep{Farnham+2019}.
The comet brightened by approximately 0.5~mag
in two distinct stages: an initial rapid rise
followed by a more gradual increase in brightness.
The observations also traced the subsequent
decline over several weeks as the ejected
material dispersed (Figure~\ref{fig:TESS Comet}).
Analysis of the images and light curve provided
information about the expansion of gas and dust
following the outburst.

TESS has also revealed cometary activity at
large heliocentric distances.
Archival observations of comet C/2014 UN271
(Bernardinelli--Bernstein), obtained in 2018
and 2020, revealed an extended coma when
the object was 23.8 and 21.2~AU from the Sun
\citep{Farnham+2021}.
The presence of a coma at these distances
indicates that cometary activity can persist
far beyond the region where water-ice
sublimation is effective.
Possible mechanisms include sublimation of
more volatile ices and changes in the physical
structure of the nucleus, although the TESS
observations do not uniquely identify the
source of the activity.

\subsection{Distant and Interstellar Objects}

TESS images have been used to search for faint
objects in the outer Solar System through
``shift-and-stack'' processing. In this technique, images are shifted
according to trial trajectories before being combined,
allowing a moving object's signal to accumulate
and reducing the contribution from stationary
background sources.
\cite{RiceLaughlin2020}
demonstrated the method by recovering three
known trans-Neptunian objects, including Sedna.
A more recent application of this technique was the recovery of the dwarf-planet candidate 2026~ED$_{138}$, discovered by \cite{Holman+2026} using data from
the Vera C.\ Rubin Observatory in October 2026.
By subtracting foreground stars and combining images along the predicted trajectory, investigators detected this approximately 19th-magnitude object in five TESS observing sectors spanning seven years, four of which preceded its discovery. These measurements independently confirmed its orbit and provided a long temporal baseline for photometry \citep{Han+2026}.

The interstellar comet 3I/ATLAS passed through the TESS field
of view several
weeks before its discovery by \cite{Tonry+2025}.
By combining images along the predicted
trajectory, investigators recovered the
comet and measured its earlier brightness
evolution \citep{Feinstein2025, Martinez_Palomera2025}.
These observations suggest that the object
may already have been active at a heliocentric
distance of approximately 6.4~AU, although
the evidence does not uniquely establish
the onset of cometary activity.
Following the comet's passage through
perihelion, TESS interrupted its regular
survey in January 2026 for dedicated
observations of 3I/ATLAS.
The resulting high-cadence images and
light curves were made publicly
available for investigations of the
comet's activity and variability
\citep{Martinez_Palomera2026}.

\section{Discussion and Outlook}
\label{sec:Discussion and Outlook}

The scientific impact of TESS can be traced to several
aspects of its design and operations. 
First, its emphasis on relatively bright stars
has enabled extensive follow-up observations
with a wide range of facilities,
from modest-aperture ground-based telescopes
to flagship space observatories. 
This includes measurements of planetary masses,
orbital parameters, and atmospheric properties.
Second, the essentially all-sky survey
has ensured that TESS observations intersect with a broad
range of astrophysical phenomena and targets of interest.
Third, the routine collection of full-frame images
has made it possible to investigate
sources throughout the field of view, without
requiring their selection in advance.
This last feature has been particularly important
for statistical studies of planet populations, as well as
investigations beyond the original exoplanet
science goals, including variable stars,
optical transients, and Solar System objects.

The mission has also benefited from its open
data policy and strong community participation.
The TESS Follow-up Observing Program coordinates
observations by a worldwide network of astronomers,
while the General Investigator program supports
community-selected observations and investigations.
Public access to TESS data through MAST, together
with community-developed analysis software,
has enabled scientific investigations well beyond
those envisioned during the mission's design.

Improvements in the temporal
sampling of TESS observations during the Extended Missions 
(Table~\ref{tab:mission_phases})
have further enhanced the utility of TESS data.
For example, shortening the cadence from 1800~s to 600~s
reduced the uncertainties in
planet-to-star radius ratios by a median of 37\%
\citep{Hernandez_Camero2023}.
The subsequent reduction from 600\,s to 200\,s opened
up the possibility of conducting systematic searches
for rapidly oscillating Ap stars using FFIs, leading
to the discovery of three new examples
\citep{Rolo2026}.
The introduction of 20~s observations
facilitated asteroseismology of Sun-like stars \citep{Huber+2022}
and investigations of the temporal substructure of stellar flares
\citep{HowardMacGregor2022}.
Shorter FFI cadences have also benefited studies of
the prompt emission from gamma-ray bursts (Section~\ref{subsec:grbs}).

A limitation of the nominal TESS sky-scanning pattern
is the relatively short duration of
continuous observations for most targets, typically 27 days per sector.
This reduces sensitivity to long-period planets and
slowly varying phenomena.
The Extended Missions have increasingly addressed
this limitation through repeated observations
and modifications to the pointing strategy.
In 2025, as a test of the engineering impacts
of longer-duration observing sectors,
two fields were observed continuously
for 54 days rather than the usual 27 days.
Subsequent observations have employed sectors with
greater geometric overlap.
These strategies trade annual sky coverage
for longer intervals of nearly continuous observation.
For exoplanet studies, this increases the range of orbital periods for which multiple transits can be detected with high probability, facilitating the discovery of longer-period and more temperate planets. Longer observing intervals also improve frequency resolution for asteroseismology, enable measurements of longer stellar rotation periods, and allow more complete characterization of the evolution of optical transients.

Looking ahead, TESS will operate alongside several
new major space observatories.
Its discoveries of
planets around bright stars will continue to
provide attractive targets for atmospheric
studies with HST, JWST, Pandora, and the forthcoming
Ariel mission \citep{Tinetti+2018}.
The European Space Agency’s PLATO
mission, scheduled for launch in 2027,
will concentrate on selected smaller
fields over longer continuous time intervals, enabling
the detection of longer-period planets and
asteroseismic studies of their host stars \citep{Rauer+2025}.
The planned Chinese mission Earth 2.0 also aims to detect transiting
Earth analogs in longer-period orbits than can 
be readily detected with TESS \citep{Ge+2026}.

The Nancy Grace Roman Space Telescope,
launched in August 2026, will provide 
infrared observations at much greater depth and
higher angular
resolution than TESS. Its planned time-domain
survey of the Galactic bulge will investigate
planetary systems through microlensing and
transits, as well as stellar variability in
crowded regions that are difficult to study
with TESS. Together, the two missions will
sample different stellar populations and
planetary environments.

TESS observations also complement the
Rubin Observatory's Legacy Survey of Space and Time,
which began in 2026. TESS provides densely sampled
photometry in a single broad optical band,
primarily for relatively bright sources,
whereas LSST provides much deeper, multi-band
observations over a decade.
For objects observed by both surveys, the
combination will be valuable for studies of
optical transients over a very wide range
of brightness levels.

The continued operation of TESS will further
increase its scientific value by extending
the temporal coverage of previously observed
regions and providing opportunities for new
discoveries. Regardless of the ultimate mission lifetime,
the accumulated TESS archive will remain useful for investigations across astrophysics,
including applications that were not anticipated when the mission was conceived.

\section{Acknowledgments} 

Throughout this article, for brevity, we have often attributed discoveries and scientific accomplishments to TESS itself. In reality, these accomplishments are the fruits of the ingenuity, dedication, and hard work of thousands of scientists around the world who have made use of TESS data. We gratefully acknowledge the entire TESS user community, whose efforts have made the mission far more scientifically rewarding than we could have envisioned at its inception.

This paper made use of data collected by the TESS mission, which are publicly available from the Mikulski Archive for Space Telescopes (MAST) operated by the Space Telescope Science Institute (STScI). Funding for the TESS mission is provided by NASA’s Science Mission Directorate. We acknowledge the use of public TESS data from pipelines at the TESS Science Office and at the TESS Science Processing Operations Center.  Resources supporting this work were provided by the NASA High-End Computing (HEC) Program through the NASA Advanced Supercomputing (NAS) Division at Ames Research Center for the production of the SPOC data products.

This research has made use of the NASA Exoplanet Archive, which is operated by the California Institute of Technology, under contract with the National Aeronautics and Space Administration under the Exoplanet Exploration Program.

\facility{TESS}
\facility{Exoplanet Archive}

\bibliography{references}{}
\bibliographystyle{aasjournal}

\end{document}